\documentclass[a4paper]{cas-sc}
\usepackage{fix-cm}
\usepackage{doi}
\usepackage{lineno}
\usepackage{blindtext}
\usepackage{hyperref}
\usepackage[numbers,sort&compress]{natbib}
\usepackage{amsmath,amssymb}
\usepackage{amsthm}
\usepackage[subnum]{cases}
\usepackage{mathtools}
\usepackage{subcaption}
\usepackage{paralist}

\usepackage{float}
\usepackage{graphicx}
\usepackage{caption}
\usepackage{subcaption}
\usepackage{algorithm}
\usepackage{algorithmicx}
\usepackage{algcompatible}
\usepackage{xcolor}
\usepackage{ulem}
\DeclareMathAlphabet{\mathcal}{OMS}{cmsy}{m}{n}   %
\DeclareRobustCommand{\Att}[1]{\ensuremath{\mathcal{A}_{\mathrm{#1}}}}
\DeclareRobustCommand{\Nor}[1]{\ensuremath{\mathcal{N}_{\mathrm{#1}}}}
\DeclareRobustCommand{\Scen}[2]{\Att{#1}--\Nor{#2}}

\usepackage{color}
\usepackage{soul}

\makeatletter
\newcommand*{\rom}[1]{\expandafter\@slowromancap\romannumeral #1@}
\makeatother

\makeatletter

\makeatletter
\def\thickhline{%
  \noalign{\ifnum0=`}\fi\hrule \@height \thickarrayrulewidth \futurelet
   \reserved@a\@xthickhline}
\def\@xthickhline{\ifx\reserved@a\thickhline
               \vskip\doublerulesep
               \vskip-\thickarrayrulewidth
             \fi
      \ifnum0=`{\fi}}
\makeatother

\newlength{\thickarrayrulewidth}
\xspaceaddexceptions{]}
\def\tsc#1{\csdef{#1}{\textsc{\lowercase{#1}}\xspace}}
\tsc{WGM}
\tsc{QE}
\tsc{EP}
\tsc{PMS}
\tsc{BEC}
\tsc{DE}

\begin{document}\sloppy
\makeatletter
\renewcommand\section{\@startsection{section}{1}{\z@}%
    {15pt \@plus 3\p@ \@minus 3\p@}%
    {4\p@}%
    {%
     \sectionfont\raggedright\hst[13pt]}}
\renewcommand\subsection{\@startsection{subsection}{2}{\z@}%
    {10pt \@plus 3\p@ \@minus 2\p@}%
    {.1\p@}%
    {%
     \ssectionfont\raggedright}}
\renewcommand\subsubsection{\@startsection{subsubsection}{3}{\z@}%
    {6pt \@plus 3\p@ \@minus 2\p@}%
    {.1\p@}%
    {%
     \ssectionfont\raggedright}}
\makeatother

\let\WriteBookmarks\relax
\def\floatpagepagefraction{1}
\def\textpagefraction{.001}
\shorttitle{\emph{G. Geffen \textit{et al.}}}
\shortauthors{G. Geffen \textit{et al.}}

\title[mode = title]{Are Electric Vehicle Platoons More Vulnerable to Cyberattacks? Policy Implications of Fleet Electrification}

\author[1]{Gabriel Geffen}
\ead{gabriel9@arizona.edu}

\author[2]{Mingfeng Shang}
\ead{mfsite@rit.edu}

\author[3]{Agrim Sachdeva}
\ead{agrim@arizona.edu}

\author[3]{Gondy Leroy}
\ead{gondyleroy@arizona.edu}

\author[1]{Yao-Jan Wu}
\ead{yaojan@arizona.edu}

\address[1]{Department of Civil and Architectural Engineering and Mechanics, The University of Arizona, Tucson, AZ, 85721, USA}

\address[2]{Department of Civil Engineering Technology, Environmental Management and Safety, Rochester Institute of Technology, Rochester, NY 14623, USA}

\address[3]{Department of Management Information Systems, The University of Arizona, Tucson, AZ, 85721, USA}

\begin{abstract}[S U M M A R Y]

The advancement of vehicle automation has transformed the transportation landscape. In parallel, the emergence of electric vehicles (EVs) continues to reshape the automotive market. As these two transitions converge, the sensing and control systems underlying partially automated vehicles, such as those equipped with adaptive cruise control (ACC), i.e., SAE Levels 1--2, introduce cybersecurity vulnerabilities that extend beyond the individual vehicle to the traffic stream itself. Of particular concern are stealthy cyberattacks, which subtly perturb control commands to evade detection while substantially degrading traffic flow. Prior research has examined the traffic impacts of such attacks only on internal combustion engine vehicles (ICEVs). It therefore remains unclear whether ACC systems in EVs and ICEVs respond differently to the same threats. More importantly, it is unknown whether EVs and ICEVs call for different defense strategies against these attacks.

To address these questions, this study develops a simulation framework comparing how stochastic false-acceleration attacks propagate through ACC platoons represented by EV- and ICEV-based car-following parameterizations. Platoons of 21 ACC-equipped vehicles, driven by 12 empirical leader trajectories from the OpenACC database, are simulated under four configurations that independently vary the ACC parameterization of the attacked vehicle and that of its followers. Traffic performance is evaluated using time-to-collision (TTC) exposure and average speed variation (ASV), and the observed propagation patterns are interpreted using local string-stability analysis.

The findings reveal an asymmetry in disturbance propagation, with EV-based ACC followers producing lower speed variation and TTC exposure than ICEV-based followers. A no-attack baseline shows that part of this gap reflects baseline car-following behavior, while the attack adds further variation that is largest when the attacked vehicle is an ICEV. When an ICEV is attacked, median ASV rises 38\% above this baseline in an ICEV platoon but only 20\% in an EV platoon, and safety-critical TTC exposure is also markedly lower in EV platoons. Furthermore, when an ICEV is attacked, raising the share of EVs in the following platoon from 0\% to 100\% reduces the attack-induced increase in safety-critical TTC exposure by 71\% and in ASV by 41\%. Half of the TTC reduction occurs by about 25\% EV penetration. These results indicate that the traffic-level consequences of a cyberattack are governed less by the attacked vehicle than by how the surrounding traffic propagates the disturbance. Fleet electrification could therefore lessen these consequences, alongside its energy and emissions benefits.

\end{abstract}

\begin{keywords}
Cybersecurity 
\sep String stability 
\sep Adaptive cruise control 
\sep Car-following 
\sep Electric vehicle 
\sep Cybersecurity policy
\end{keywords}

\maketitle

\section{Introduction}\label{sec:intro}

Vehicle automation has progressed rapidly and become an increasingly important component of transportation systems~\cite{wang2022policy}. Among commercially deployed automation technologies, adaptive cruise control (ACC), typically classified as Society of Automotive Engineers (SAE) Levels 1--2~\cite{sae2018}, represents one of the earliest and most widely available forms of automated driving. As an extension of conventional cruise control, ACC automatically regulates a vehicle's speed to maintain a desired following distance from the preceding vehicle.

Although higher levels of vehicle automation (e.g., Level 5) are generally expected to improve traffic performance, for example by increasing roadway throughput and improving string stability~\cite{talebpour2016influence}, recent field experiments and simulation studies have shown that commercially available ACC systems may instead adversely affect traffic flow~\cite{shang2021impacts,gunter2020are,makridis2021openacc}. In particular, these systems have been found to be string unstable, meaning that small speed perturbations introduced by a lead vehicle can grow as they propagate along the platoon of vehicles~\cite{shang2021impacts,shang2022novel,gunter2020are}.

Automated driving systems rely on increasingly sophisticated sensing, perception, and control architectures to support real-time decision-making and vehicle maneuvering~\cite{wang2020modeling,koscher2010experimental}. Connected automated vehicles may additionally exchange information through vehicle-to-vehicle (V2V) and vehicle-to-infrastructure (V2I) communication networks, while commercially available ACC systems primarily depend on onboard sensors and embedded longitudinal controllers. These sensing, control, and communication components, however, also introduce cybersecurity vulnerabilities that may compromise vehicle operation and threaten traffic safety~\cite{koscher2010experimental,alipour2020impact}.

Among these threats, stealthy cyberattacks are of particular concern. Unlike overt attacks that produce immediately noticeable malfunctions, stealthy attacks subtly manipulate sensor measurements or control signals while remaining difficult to detect using conventional safety and diagnostic systems~\cite{wang2023novel}. For example, an attacker may inject small but persistent perturbations into acceleration commands, sensor readings, or throttle inputs, gradually degrading vehicle performance without triggering immediate intervention~\cite{li2024detecting}. Such an attack injects an additional perturbation that propagates beyond the attacked vehicle; in a platoon already prone to disturbance amplification, it produces increasingly severe downstream effects~\cite{alipour2020impact,wang2020modeling}. Whether the injected disturbance is attenuated or amplified depends on the car-following dynamics of the vehicles that receive and propagate it.

\begin{figure}[pos=tp!]
    \centering
    \begin{subfigure}[b]{0.49\linewidth}
        \centering
        \includegraphics[width=\linewidth]{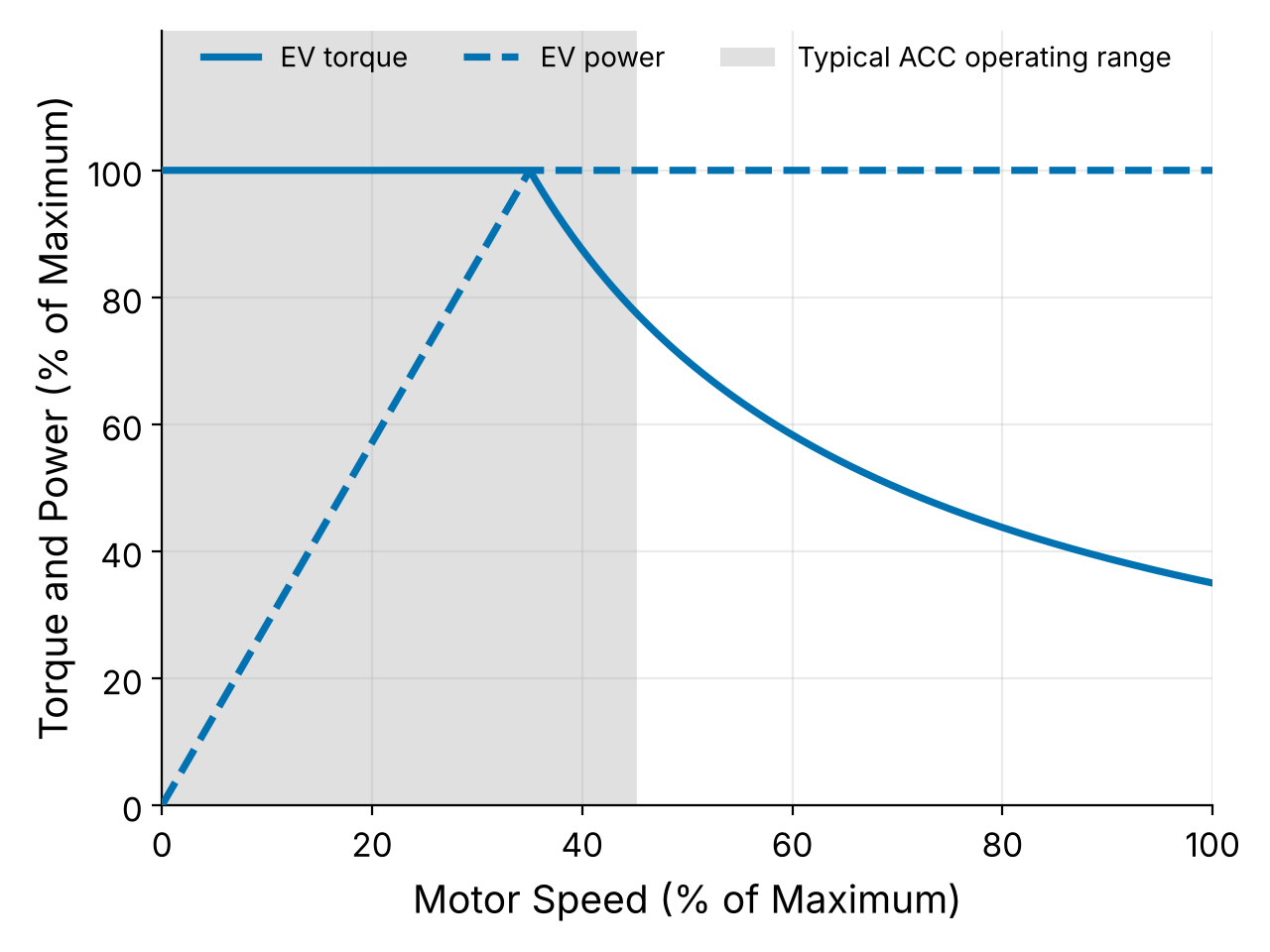}
        \caption{EV}
        \label{fig:powertrain_ev}
    \end{subfigure}
    \hfill
    \begin{subfigure}[b]{0.49\linewidth}
        \centering
        \includegraphics[width=\linewidth]{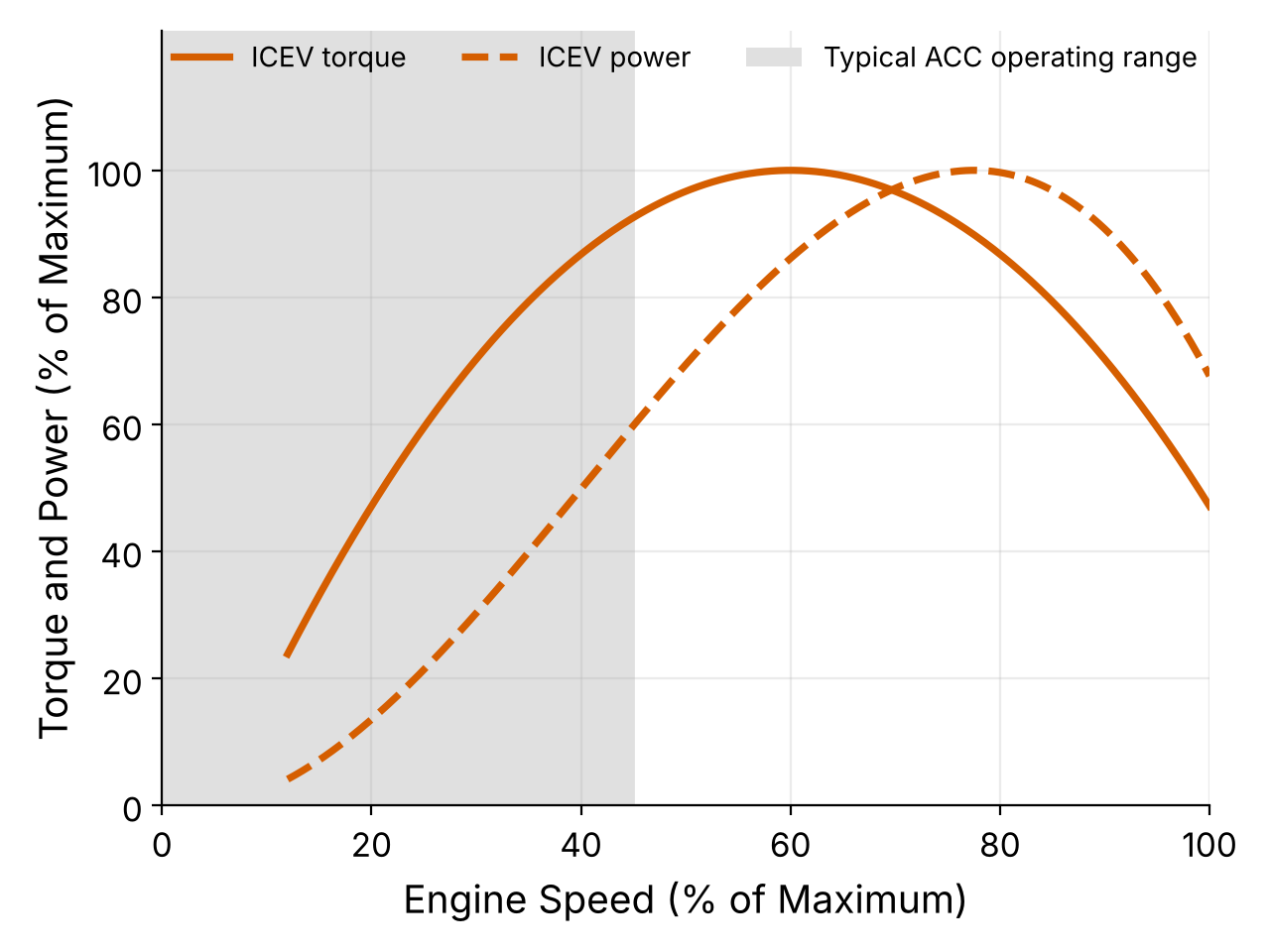}
        \caption{ICEV}
        \label{fig:powertrain_icev}
    \end{subfigure}
    \caption{Schematic torque and power curves for (a) an EV and (b) an ICEV, each normalized to its maximum value. The shaded band marks the low-speed range in which ACC systems typically operate. Within this range, the electric motor delivers full torque and reaches its maximum power, whereas the combustion engine reaches only about 60\% of its maximum power. Curve shapes are idealized and adapted from~\cite{zare2026generalized}.}
    \label{fig:powertrain}
\end{figure}

Concurrently, the transportation community is undergoing a major transformation driven by the growing adoption of electric vehicles (EVs)~\cite{zare2023modeling}. EVs accounted for roughly 25\% of new car sales worldwide in 2025, with adoption varying considerably across regions. Sales shares were just under 10\% in the United States, 28\% in Europe, nearly 55\% in China, and 95.9\% in Norway~\cite{iea2026evoutlook,ofv2026norway}. Fleet composition lags these sales figures, with EVs making up about 5\% of the global car stock, rising to above 20\% in Denmark and more than one-third in Norway~\cite{iea2026evoutlook}. As EVs come to occupy a substantial share of the traffic stream, their vehicle-level characteristics increasingly shape traffic-level behavior, and those characteristics differ from traditional internal combustion engine vehicles (ICEVs) in propulsion, torque generation, and braking~\cite{he2023real,acedo2025impacts}. Fig.~\ref{fig:powertrain} illustrates the main mechanical difference. An electric motor delivers its maximum torque from a standstill and reaches its maximum power at low motor speeds. An internal combustion engine reaches its peak torque and power only at higher engine speeds, above the range in which ACC systems typically operate~\cite{zare2026generalized}. Electric powertrains also provide regenerative braking. Together, these characteristics alter both vehicle-level longitudinal dynamics and the implementation of ACC control. Prior studies have shown that EVs can provide more rapid acceleration and deceleration responses, whereas ICEVs may exhibit delayed responses to the acceleration demands imposed by ACC systems~\cite{zare2023modeling,zare2026generalized}.

Consequently, EV-based ACC systems may exhibit longitudinal behavior that differs systematically from that of ICEV-based ACC systems. Recent empirical evidence suggests that EV-based ACC vehicles can produce smoother and more responsive car-following trajectories, with more favorable traffic-flow and safety outcomes~\cite{geffen2026safety}. These differences suggest that EV-based ACC followers may be better able to attenuate disturbances that would otherwise be amplified by ICEV-based ACC dynamics. Whether these favorable characteristics also translate into greater resilience to cyberattack-induced disturbances, however, remains unknown.

Despite the growing differences between EV- and ICEV-based ACC systems, existing studies of cyberattacks on ACC vehicles have modeled homogeneous platoons in which the attacked vehicle and its followers share the same conventional ICEV-based dynamics. These studies therefore cannot distinguish between two conceptually different powertrain effects. The first is an attacked-vehicle effect: under the same injected attack, an EV-based ACC vehicle and an ICEV-based ACC vehicle may exhibit different speed and acceleration responses, thereby transmitting different initial disturbances to the vehicles behind them. The second is a follower-platoon effect: once the disturbance has been generated, EV-based and ICEV-based ACC followers may differ in whether they attenuate or amplify it as it propagates through the platoon. Existing studies have not independently isolated these two effects, and it therefore remains unclear whether attack severity is governed primarily by the propulsion type of the attacked vehicle or by that of the following platoon.

The distinction between the propulsion type of the attacked vehicle and that of the following platoon also results in direct policy implications. If cybersecurity standards, traffic-management strategies, and fleet-level risk assessments continue to rely on homogeneous vehicle assumptions, they may fail to capture the asymmetric traffic-flow consequences of the same cyberattack across EV- and ICEV-based ACC platoons. Policymakers therefore cannot rely on a one-size-fits-all representation of automated vehicles when evaluating cyberattack risk in an increasingly EV fleet.

In this study, we examine how stealthy cyberattack-induced disturbances propagate through EV- and ICEV-based ACC platoons in a controlled simulation environment. Using empirically calibrated car-following models, we independently vary the propulsion type of the attacked vehicle and that of the following platoon to distinguish the attacked-vehicle effect from the follower-platoon effect. We investigate whether these two dimensions produce asymmetric effects on attack severity and whether attack severity is governed primarily by the propulsion type of the attacked vehicle or by that of the following platoon. We then derive implications for fleet electrification policy: cybersecurity standards, traffic-management strategies, and fleet-level risk assessments need to account for the propulsion composition of the traffic stream.

The contributions of this study are twofold:
\begin{itemize}

    \item This study separates the attacked-vehicle effect from the follower-platoon effect by independently varying the propulsion type of the attacked vehicle and its followers, and quantifies the contribution of each to attack severity.

   \item This study extends transportation cybersecurity analysis beyond individual vehicle vulnerability to the traffic-level impact of compromised longitudinal control and links it to fleet electrification policy. The findings show that fleet composition and traffic-flow stability shape attack severity, with implications for cybersecurity standards, traffic operations, and automotive cybersecurity practices.

\end{itemize}

The remainder of this paper is organized as follows. Section~\ref{sec:related-work} reviews the relevant literature on traffic-flow cybersecurity, EV- and ICEV-based ACC dynamics, and transportation cybersecurity policy. Section~\ref{sec:models} introduces the car-following models and calibrated ACC parameterizations and analyzes their local string stability, while Section~\ref{sec:attack-taxonomy} presents the attack model and motivates the focus on stochastic false-acceleration attacks.  Section~\ref{sec:methodology} describes the experimental design, including the empirical leader trajectories, platoon configurations, attack settings, and evaluation metrics. Section~\ref{sec:results} presents the simulation results. Section~\ref{sec:discussion} interprets the asymmetric propagation patterns and discusses their policy implications. Finally, Section~\ref{sec:conclusions} summarizes the main findings, limitations, and directions for future research.

\section{Related Work}\label{sec:related-work}

This section reviews three bodies of literature that motivate the present study. First, we examine traffic-flow cybersecurity research and its common reliance on homogeneous, conventionally powered vehicle models. Second, we review empirical and modeling evidence that EV- and ICEV-based ACC systems exhibit distinct longitudinal car-following dynamics. Third, we examine cybersecurity policy and standards to assess whether current risk frameworks account for powertrain-dependent traffic-level consequences. Together, these studies motivate the need to distinguish the effect of the attacked vehicle's propulsion type from that of the following platoon.

\subsection{Cybersecurity in Vehicle Traffic Flow}\label{sec:cybersecurity-in-traffic}

Research on cybersecurity in traffic systems has developed largely independently of vehicle electrification. Existing studies examine attack detection, communication spoofing, and sensor manipulation within CAV environments~\cite{li2023exploring,li2024detecting,wang2024analytical,wang2020modeling}, developing valuable models for understanding how cyberattacks affect core traffic flow concepts such as string stability~\cite{alipour2020impact}, throughput~\cite{wang2023novel}, and network performance~\cite{wang2024analytical}.

However, this body of work largely models vehicles as conventional internal combustion vehicles, often implicitly so. For example, studies quantifying energy impacts typically rely on the VT-Micro model to estimate instantaneous fuel consumption, a model developed using data from conventional light-duty trucks and automobiles~\cite{li2023exploring}. More broadly, many analytical studies assume homogeneous vehicle dynamics~\cite{wang2024analytical}, which prevents meaningful evaluation of mixed or electrified fleet conditions. While some studies evaluate traffic degradation, instability, and increased crash risk under cyberattack~\cite{alipour2020impact,wang2023novel}, these findings rest on vehicle assumptions that do not reflect emerging electrified fleet compositions, limiting their applicability to real-world transportation systems as EV adoption increases.

A separate, smaller body of work addresses EV cybersecurity directly, but largely from an infrastructure and network perspective rather than a mobility or traffic operations standpoint, focusing on charging infrastructure, battery management systems, onboard electronics, and grid communication interfaces~\cite{hamdare2023cybersecurity,chandwani2020cybersecurity,koscher2010experimental}. In this literature, EVs are commonly modeled as stationary assets within the electrical ecosystem~\cite{chandwani2020cybersecurity,johnson2022cybersecurity} rather than as dynamic participants in a transportation system, and the work rarely engages with traffic flow theory, platoon stability, or vehicle interaction models. As a result, neither traffic-flow cybersecurity research nor EV cybersecurity research has examined how powertrain type influences the traffic flow. In particular, existing homogeneous vehicle assumptions do not allow researchers to distinguish whether differences between EVs and ICEVs arise at the attacked vehicle, where the initial disturbance is generated, or within the following platoon, where that disturbance is attenuated or amplified. %

\subsection{Behavioral and Mechanical Differences Between EVs and ICEVs in Car-Following}\label{sec:ev-icev-differences}

A growing body of empirical work demonstrates that EVs and ICEVs differ meaningfully in their longitudinal driving dynamics, differences that propagate directly into car-following behavior. Electric powertrains provide rapid torque response and regenerative braking, longitudinal response characteristics that may not be fully represented by car-following models calibrated primarily on ICEV data~\cite{zare2024electric}. Field experiments with ACC-equipped vehicles confirm these differences empirically, with EVs exhibiting asymmetric speed adjustments and smoother acceleration profiles than their ICEV counterparts~\cite{liu2025phase}. These differences change how vehicles interact during car-following. They represent changes in how vehicles interact during car-following.

Researchers have begun to address these mechanical differences across two general approaches: modeling and empirical studies. On the modeling side, studies find that car-following models built for conventional vehicles miss key EV behaviors, motivating new formulations that account for regenerative braking and rapid torque delivery and showing that these behaviors affect traffic stability and roadway capacity~\cite{li2019car,zare2024electric}. On the empirical side, comparisons of real ACC-enabled EV and ICEV trajectories confirm that these differences are visible in practice. EVs drive more smoothly, follow at shorter spacing, and produce fewer critical safety events and lower emissions at the platoon level~\cite{geffen2026safety}, with field experiments demonstrating that these same powertrain characteristics can translate into substantial capacity gains at bottlenecks~\cite{lapardhaja2023unlocking}. Taken together, the modeling and empirical studies indicate that powertrain type shapes how vehicles follow one another in traffic.

However, this literature characterizes EV and ICEV car-following primarily in the absence of cyberattacks. It remains unknown whether these powertrain-dependent dynamics affect the motion response of an attacked vehicle, the downstream attenuation or amplification of the resulting disturbance, or both. Consequently, existing evidence does not establish whether the propulsion type of the attacked vehicle or that of the following platoon is more consequential under cyberattack.

\subsection{Policy and Practice in Vehicle Cybersecurity}\label{sec:policy-and-practice}

On the policy side, vehicle cybersecurity governance has developed as a patchwork of industry standards and emerging regulation that struggles to keep pace with the technologies it oversees. Foundational standards such as SAE J3061 (\textit{Cybersecurity Guidebook for Cyber-Physical Vehicle Systems})~\cite{sae2016j3061} and ISO/SAE 21434 (\textit{Road vehicles---Cybersecurity engineering}) establish engineering requirements and risk vocabularies for cybersecure vehicle development~\cite{isosae2021cybersecurity}. However, \citep{khan2023cybersecurity} observe that the technological advancement of CAVs is outpacing the current regulatory regime, producing a disconnect between legislators, technology, and stakeholders. Their synthesis of cybersecurity regulation connects the obligations of road operators, service providers, automakers, and consumers into a proposed framework~\cite{khan2023cybersecurity}. However, this framework frames cybersecurity as a matter of compliance, liability, and data governance rather than of traffic operations. Even within the United States, regulatory approaches diverge sharply across states, ranging from hands-off executive orders to consolidated legislative frameworks~\cite{urban2021past}. These inconsistent approaches have resulted in the absence of a consistent national policy on cyber-resilient vehicle operations.

Recent federal legislation illustrates both progress and the persistence of this operational blind spot. The Building Unrivaled Infrastructure and Long-term Development for America's 250th Act (BUILD America 250 Act; H.R.~8870), the proposed five-year surface transportation reauthorization, establishes the first federal framework for automated driving system-equipped commercial vehicles, requiring manufacturers to demonstrate safety through a formal safety case that must address cybersecurity alongside hardware, software, and crash response~\cite{hr8870build2026}. The bill further mandates studies of cybersecurity and physical risks from advanced transportation technologies and restricts procurement of light detection and ranging (LiDAR) sensors from countries of concern~\cite{hr8870build2026}. Yet its treatment of electrification remains purely fiscal, establishing federal registration fees for EVs and plug-in hybrids without engaging EVs as operationally distinct participants in the transportation system~\cite{hr8870build2026}. Cybersecurity and electrification thus appear in the same legislation but never intersect.

This separation matters because simulation-based policy research increasingly shows that fleet composition itself is a safety-relevant policy variable. \citep{antonakaki2024driving} demonstrate that the coexistence of automated and conventional vehicles introduces traffic heterogeneity with both beneficial and detrimental safety effects that vary with penetration rate, concluding that policymakers must pursue adaptive infrastructure and traffic rules to manage mixed-traffic conditions~\cite{antonakaki2024driving}. However, this line of work considers heterogeneity only along the automation dimension, neither the electrification of the fleet nor its exposure to cyberattack enters the analysis. As a result, current policy and standards provide limited guidance on how fleet powertrain composition may shape the traffic-level consequences of a successful cyberattack. %

Taken together, these three bodies of literature reveal a specific unresolved question. Traffic-flow cybersecurity research has established that attacks can disrupt platoon behavior, but it generally assumes homogeneous and conventionally powered vehicles. EV cybersecurity research has documented vulnerabilities in charging, communication, and onboard electronic systems, but rarely examines mobility or platoon-level consequences in traffic. In parallel, car-following research has established that EV- and ICEV-based ACC systems exhibit distinct longitudinal dynamics, but has not examined how those differences shape cyberattack-induced disturbance propagation. Consequently, existing research does not distinguish whether powertrain type matters primarily at the attacked vehicle, where the disturbance is introduced, or within the following platoon, where it is attenuated or amplified. Current policy and regulatory frameworks similarly provide limited guidance on these powertrain-dependent traffic-level consequences. This study addresses this gap by independently varying the propulsion type of the attacked vehicle and the following platoon and examining their respective effects on disturbance propagation and safety outcomes.

\section{Car-Following Models}\label{sec:models}

\begin{figure}[pos=tp!]
    \centering
    \includegraphics[
        trim={6cm 10cm 6cm 7cm},
        clip,
        width=0.7\linewidth
    ]{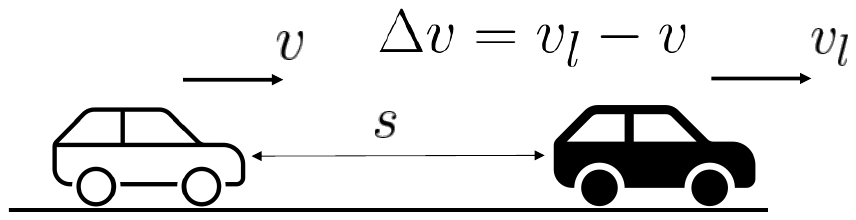}
    \caption{Illustration of the car-following variables used in the longitudinal vehicle model.}
    \label{fig:cfm}
\end{figure}

Car-following models describe how a vehicle adjusts its longitudinal motion in response to the state of the preceding vehicle and are widely used to analyze microscopic traffic-flow dynamics~\cite{talebpour2016influence,de2021calibrating,shang2022novel}. These models represent vehicle interactions through relationships among spacing, speed, and relative speed. A general car-following model can be written as

\begin{equation}
    a_i^t
    =
    f\left(
    s_i^t,\,
    v_i^t,\,
    \Delta v_i^t
    \right),
    \label{eq:cf_general}
\end{equation}

where \(a_i^t\) is the acceleration of vehicle \(i\) at time \(t\), \(v_i^t\) is its speed, and \(s_i^t\) is the net spacing between vehicle \(i\) and its leader \(i-1\). The relative speed is defined as

\begin{equation}
    \Delta v_i^t
    =
    v_{i-1}^t-v_i^t,
    \label{eq:relative_speed}
\end{equation}

such that \(\Delta v_i^t<0\) indicates that the following vehicle is traveling faster than its leader. An illustration of the car-following variables is shown in Fig.~\ref{fig:cfm}.

\subsection{Intelligent Driver Model Formulation}
\label{sec:idm-formulation}

Among the many formulations of Eq.~\eqref{eq:cf_general}, the Intelligent Driver Model (IDM)~\cite{treiber2000congested} has been widely applied to both human-driven and ACC-equipped vehicles~\cite{shang2021impacts}. The IDM acceleration is given by

\begin{equation}
    a_i^t
    =
    a
    \left[
    1
    -
    \left(
    \frac{v_i^t}{v_0}
    \right)^{\delta}
    -
    \left(
    \frac{
    s_i^*(v_i^t,\Delta v_i^t)
    }{
    s_i^t
    }
    \right)^2
    \right],
    \label{eq:idm_acc}
\end{equation}

where the desired dynamic gap is

\begin{equation}
    s_i^*(v_i^t,\Delta v_i^t)
    =
    s_0
    +
    v_i^t \tau
    -
    \frac{
    v_i^t\Delta v_i^t
    }{
    2\sqrt{ab}
    }.
    \label{eq:idm_gap}
\end{equation}

The parameter \(v_0\) represents the desired free-flow speed, \(\tau\) is the desired time headway, \(s_0\) is the minimum spacing, \(\delta\) is the acceleration exponent, \(a\) is the maximum acceleration, and \(b\) is the comfortable deceleration. 

In this study, EV-based and ICEV-based ACC vehicles share the same IDM functional form but are represented using distinct empirically calibrated parameter vectors,

\begin{equation}
    \boldsymbol{\theta}^{p}
    =
    \left(
    v_0^{p},
    \tau^{p},
    s_0^{p},
    \delta^{p},
    a^{p},
    b^{p}
    \right),
    \qquad
    p\in\{\mathrm{EV},\mathrm{ICEV}\}.
    \label{eq:idm_parameter_vector}
\end{equation}

Therefore, the IDM captures differences in observed longitudinal car-following behavior while maintaining a common model structure across the two propulsion types.

\subsection{ICEV-Based ACC Car-Following Dynamics}
\label{sec:icev-model}

The ICEV-based ACC model uses an IDM parameter set calibrated from experimental trajectories of commercially available ACC-equipped vehicles with internal combustion engine powertrains~\cite{de2021calibrating}. The corresponding parameter vector is defined as

\begin{equation}
    \boldsymbol{\theta}^{\mathrm{ICEV}}
    =
    \left(
    v_0^{\mathrm{ICEV}},
    \tau^{\mathrm{ICEV}},
    s_0^{\mathrm{ICEV}},
    \delta^{\mathrm{ICEV}},
    a^{\mathrm{ICEV}},
    b^{\mathrm{ICEV}}
    \right).
    \label{eq:icev_parameter_vector}
\end{equation}

This parameterization represents the longitudinal car-following behavior observed in commercially available ICEV-based ACC systems and serves as the conventional ACC baseline for comparison with the EV-based model.

\subsection{EV-Based ACC Car-Following Dynamics}
\label{sec:ev-model}

The EV-based ACC model uses a separately calibrated IDM parameter set derived from experimental trajectories of ACC-equipped electric vehicles~\cite{zare2023modeling}. The corresponding parameter vector is defined as

\begin{equation}
    \boldsymbol{\theta}^{\mathrm{EV}}
    =
    \left(
    v_0^{\mathrm{EV}},
    \tau^{\mathrm{EV}},
    s_0^{\mathrm{EV}},
    \delta^{\mathrm{EV}},
    a^{\mathrm{EV}},
    b^{\mathrm{EV}}
    \right).
    \label{eq:ev_parameter_vector}
\end{equation}

Table~\ref{tab:idm_params} summarizes the two calibrated parameter sets. The EV-based parameters are taken from~\cite{zare2023modeling} at the ``Long'' following-gap setting and the ICEV-based parameters from~\cite{de2021calibrating} at the ``Max'' following-gap setting. The two parameter sets are calibrated from field data of commercially available EV- and ICEV-based ACC vehicles and therefore represent ACC behavior as deployed, reflecting both powertrain characteristics and manufacturer tuning. Both propulsion types are represented using the same IDM functional form, while their distinct longitudinal behavior is captured through separately calibrated parameters. Compared with the ICEV-based parameterization, the EV-based model is characterized by a shorter desired time headway and minimum spacing, a lower acceleration exponent, and higher calibrated acceleration and deceleration parameters. These differences reflect the distinct longitudinal car-following behavior observed in experimental EV-based ACC trajectories. 

\begin{table}[pos=tp!]
\centering
\caption{Calibrated IDM parameter sets used to represent EV- and ICEV-based ACC vehicles.}
\label{tab:idm_params}
\begin{tabular}{c l c c}
\toprule
\textbf{Parameter} & \textbf{Description} & \textbf{EV}~\cite{zare2023modeling} & \textbf{ICEV}~\cite{de2021calibrating} \\
\midrule
$v_0$     & Desired speed (m/s)                 & 33.36 & 44.10 \\
$\tau$    & Desired time headway (s)            & 1.67  & 2.20  \\
$s_0$     & Minimum spacing (m)                 & 2.41  & 6.30  \\
$\delta$  & Acceleration exponent               & 3.96  & 15.50 \\
$a$       & Maximum acceleration (m/s$^2$)      & 1.86  & 0.60  \\
$b$       & Comfortable deceleration (m/s$^2$)  & 8.96  & 5.20  \\
\bottomrule
\end{tabular}
\end{table}

\subsection{Local String Stability of the Calibrated Models}
\label{sec:stability-analysis} 

This subsection examines the local string-stability characteristics of the calibrated EV- and ICEV-based car-following models. This analysis provides theoretical context for comparing their tendencies to propagate externally introduced disturbances.

Each vehicle follows the general car-following equation in Eq.~\eqref{eq:cf_general}, where acceleration depends on the spacing
$s_i=x_{i-1}-x_i-l_{i-1}$, speed $v_i$, and relative speed
$\Delta v_i=v_{i-1}-v_i$. The propagation of sufficiently small disturbances near uniform flow can therefore be examined using the string-stability properties of the calibrated models.

Linearizing the car-following law around a uniform-flow equilibrium
$(s_e,v_e)$ with $\Delta v_e=0$, and defining
$\tilde{s}_i=s_i-s_e$ and $\tilde{v}_i=v_i-v_e$, yields

\begin{equation}
\label{eq:linearized-main}
\dot{\tilde{s}}_i
=
\tilde{v}_{i-1}-\tilde{v}_i,
\qquad
\dot{\tilde{v}}_i
=
f_s\tilde{s}_i
+
f_v\tilde{v}_i
+
f_{\Delta v}
\left(
\tilde{v}_{i-1}-\tilde{v}_i
\right).
\end{equation}

The coefficients in Eq.~\eqref{eq:linearized-main} are the sensitivities of the car-following function evaluated at equilibrium:

\begin{equation}
\label{eq:sensitivities-main}
f_s
=
\left.
\frac{\partial f}{\partial s_i}
\right|_e
>0,
\qquad
f_v
=
\left.
\frac{\partial f}{\partial v_i}
\right|_e
<0,
\qquad
f_{\Delta v}
=
\left.
\frac{\partial f}{\partial \Delta v_i}
\right|_e
>0.
\end{equation}

Here, $f_s$ represents the response to spacing deviations, $f_v$ represents the response to the ego vehicle's speed, and $f_{\Delta v}$ represents the response to relative-speed deviations.

Following Wilson and Ward~\cite{wilson2011car}, the local string stability of uniform flow is characterized by

\begin{equation}
\label{eq:lambda2-main}
\lambda_2
=
\frac{f_s}{f_v^3}
\left(
\frac{1}{2}f_v^2
-
f_{\Delta v}f_v
-
f_s
\right).
\end{equation}

Uniform flow is locally string-stable when $\lambda_2<0$ and locally string-unstable when $\lambda_2\geq0$, indicating that sufficiently small disturbances tend to grow as they propagate through the platoon.

\label{sec:idm-lambda2}

To compare the two calibrated parameterizations, we evaluate Eq.~\eqref{eq:lambda2-main} using the IDM in Eqs.~\eqref{eq:idm_acc}--\eqref{eq:idm_gap}. At equilibrium,

\begin{equation}
\label{eq:idm-equilibrium-gap}
s_e
=
\frac{
s_0+\tau v_e
}{
\sqrt{
1-\left(v_e/v_0\right)^\delta
}
}.
\end{equation}

The corresponding IDM sensitivities are

\begin{equation}
\label{eq:idm-sensitivities}
f_s
=
\frac{
2a\left(s_0+\tau v_e\right)^2
}{
s_e^3
},
\end{equation}

\begin{equation}
\label{eq:idm-speed-sensitivity}
f_v
=
-
\frac{
a\delta v_e^{\delta-1}
}{
v_0^\delta
}
-
\frac{
2a\left(s_0+\tau v_e\right)\tau
}{
s_e^2
},
\end{equation}

and

\begin{equation}
\label{eq:idm-relative-speed-sensitivity}
f_{\Delta v}
=
\frac{
a\left(s_0+\tau v_e\right)v_e
}{
s_e^2\sqrt{ab}
}.
\end{equation}

Substituting Eqs.~\eqref{eq:idm-sensitivities}--\eqref{eq:idm-relative-speed-sensitivity} into Eq.~\eqref{eq:lambda2-main} makes $\lambda_2$ a function of the equilibrium speed $v_e$ and the calibrated IDM parameter vector

\begin{equation}
\boldsymbol{\theta}
=
\left(
v_0,\tau,s_0,\delta,a,b
\right).
\end{equation}

\begin{figure}[pos=tp!]
    \centering
    \includegraphics[width=0.72\linewidth]
    {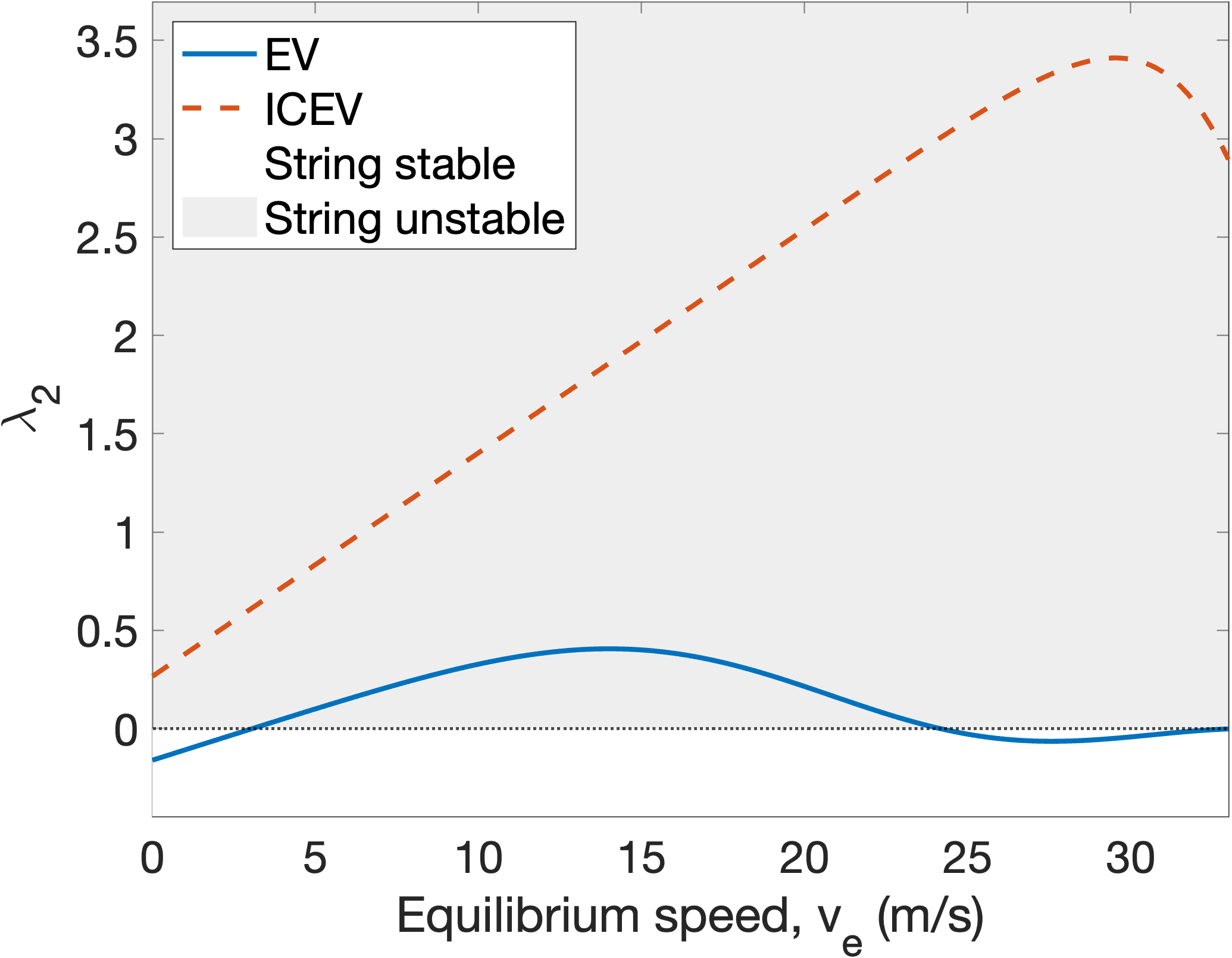}
    \caption{String-stability coefficient $\lambda_2$ as a function of equilibrium speed $v_e$ for the calibrated EV- and ICEV-based IDM parameterizations. The gray region denotes locally string-unstable conditions, $\lambda_2\geq0$, whereas the unshaded region denotes locally string-stable conditions, $\lambda_2<0$. The ICEV-based model remains locally string-unstable throughout the examined range, while the EV-based model becomes locally string-stable at approximately $v_e=24.2~\mathrm{m/s}$.}
    \label{fig:lambda2}
\end{figure}

Figure~\ref{fig:lambda2} presents the resulting values of $\lambda_2$
for the EV- and ICEV-based parameterizations in
Table~\ref{tab:idm_params}. The ICEV-based model yields
$\lambda_2>0$ throughout the examined equilibrium-speed range,
indicating a persistent amplification of  disturbances. The EV-based model exhibits a different, equilibrium speed-dependent pattern.
Its $\lambda_2$ values are negative at very low equilibrium speeds,
become positive over an intermediate-speed range, and cross back below
zero at approximately $v_e=24.2~\mathrm{m/s}$. The calibrated EV model
is therefore locally string-stable at low and high equilibrium speeds
but locally string-unstable over the intermediate-speed range. Even
within this unstable range, the EV-based model yields substantially
smaller positive values of $\lambda_2$ than the ICEV-based model,
indicating a weaker amplification of  disturbances. Because $\lambda_2$ describes small disturbances around uniform flow, it is used here as a qualitative indicator of whether each model amplifies or attenuates disturbances.

\section{Attack Model}
\label{sec:attack-taxonomy} 

Cyberattacks affecting longitudinal ACC operation can intervene at different locations within the sensing and control loop. Prior traffic-flow cybersecurity studies consider three representative mechanisms: direct manipulation of acceleration commands, corruption of perceived vehicle states, and disruption of timely information exchange~\cite{wang2020modeling,li2024detecting}. These mechanisms differ not only in where they intervene in the control process, but also in how directly their effects can be related to vehicle motion and downstream traffic-flow dynamics.

This study focuses on false-acceleration attacks. These attacks inject the same signal directly at the control output of both EV- and ICEV-based vehicles, so any difference in the resulting disturbance arises from vehicle dynamics alone. Under data-poisoning and denial-of-service attacks, the disturbance instead depends on how each controller processes corrupted or delayed inputs~\cite{wang2023novel,li2024detecting}, which confounds the powertrain effect with sensing and communication effects. False-acceleration attacks therefore allow the attacked-vehicle effect to be separated from the follower-platoon effect.

\label{sec:false-acceleration}

False-acceleration attacks directly manipulate the acceleration command generated by the ACC controller. In the absence of an attack, vehicle \(i\) determines its acceleration according to the baseline car-following law introduced in Eq.~\eqref{eq:cf_general}. When the vehicle is attacked, an externally injected perturbation is added to the commanded acceleration:

\begin{equation}
a_i^t =
\begin{cases}
f\left(
s_i^t,\,
v_i^t,\,
\Delta v_i^t;\,
\boldsymbol{\theta}_i
\right),
& \text{when not attacked}, \\[4pt]
f\left(
s_i^t,\,
v_i^t,\,
\Delta v_i^t;\,
\boldsymbol{\theta}_i
\right)
+
\varepsilon_i^t,
& \text{when attacked},
\end{cases}
\label{eq:false_acceleration}
\end{equation}

where \(\varepsilon_i^t\) denotes the externally injected attack signal. Because the perturbation acts directly on the controller output, its immediate effect is not mediated through the car-following model's interpretation of spacing or relative-speed measurements. Instead, the attack appears directly as a disturbance to the longitudinal acceleration of the attacked vehicle.

The resulting speed and spacing response of the attacked vehicle nevertheless depends on its underlying car-following parameterization \(\boldsymbol{\theta}_i\). The motion disturbance generated at the attacked vehicle is subsequently transmitted to downstream vehicles through ordinary car-following interactions. Because the perturbation is additive, it does not alter the local sensitivities of the car-following function, so its downstream propagation is governed by the string-stability properties characterized in Section~\ref{sec:stability-analysis}. Thus, the false-acceleration formulation provides a direct connection between a cyber manipulation at the control-command level and the resulting disturbance observed in the traffic stream.

The attack signal may be deterministic or stochastic. A deterministic attack may take the form of a constant bias, periodic waveform, or other prescribed signal, whereas a stochastic attack may be represented by random acceleration perturbations. %

\section{Experimental Design}
\label{sec:methodology} 

This section describes the empirical leader trajectories, platoon configurations, cyberattack implementation, and evaluation metrics used in the simulation analysis. The framework is designed to compare the effects of the attacked vehicle's propulsion type and the following platoon's propulsion type under otherwise consistent experimental conditions.

The simulations are implemented in Python~\cite{vanrossum2009python}, with NumPy~\cite{harris2020numpy} used for vehicle-state updates and numerical integration. Pandas~\cite{mckinney2010pandas} and Matplotlib~\cite{hunter2007matplotlib} are used for post-processing and visualization, while trajectory selection and preprocessing of the OpenACC data are performed in R~\cite{rcoreteam}.

\subsection{Empirical Leader Trajectories}
\label{sec:data}

Leader trajectories are drawn from the OpenACC database, an open collection of car-following experiments conducted using commercially available ACC-equipped vehicles~\cite{makridis2021openacc}. OpenACC has been widely used to study the longitudinal behavior of production ACC systems and their traffic-level impacts~\cite{makridis2020empirical,geffen2026safety}, providing an empirical basis for subjecting the simulated platoons to realistic speed fluctuations. Using multiple empirical leader trajectories drawn from two distinct OpenACC campaigns reduces the influence of any single driving profile or campaign-specific event and allows the simulation scenarios to be compared under a common set of observed speed inputs.

Runs are drawn from the AstaZero and Casale campaigns, which together cover closed test-track and public-motorway driving. Candidate runs are screened against three requirements imposed by the simulation design. First, a run must provide a continuous lead-vehicle speed channel sampled uniformly at 10\,Hz with no missing or physically implausible observations, so that the leader profile can be prescribed directly without interpolation or resampling. Second, a run must last at least $50\,\mathrm{s}$ after the burn-in period, since a disturbance requires roughly $46\,\mathrm{s}$ to reach the last follower. Third, the prescribed leader speed must remain at or below the desired speed of both calibrated parameterizations for the entire run, since a leader traveling faster than the desired speed forces followers to fall progressively behind the leader without recovering.

From the runs meeting these conditions, a sample of $M=12$ leader trajectories is retained, 10 from AstaZero and 2 from Casale. Summary characteristics are reported in Table~\ref{tab:leader_traj}.

\begin{table}[pos=tp!]
\centering
\caption{Characteristics of the 12 empirical OpenACC leader trajectories used as simulation inputs. Values are ranges across the runs retained from each campaign, and the speed and acceleration standard deviations (SD) are computed within each run.} 

\label{tab:leader_traj}
\begin{tabular}{l c c c c c}
\toprule
\textbf{Campaign} & \textbf{Trajectories} & \textbf{Duration (s)} & \textbf{Speed (m/s)} & \textbf{Speed SD (m/s)} & \textbf{Accel. SD (m/s\textsuperscript{2})} \\
\midrule
AstaZero & 10 & 905--2{,}263 & 0.0--27.7 & 3.2--6.0 & 0.25--0.44 \\
Casale   &  2 & 253--326     & 0.0--27.3 & 3.4--8.9 & 0.73--0.94 \\
\midrule
\textbf{Total} & \textbf{12} & \textbf{253--2{,}263} & \textbf{0.0--27.7} & \textbf{3.2--8.9} & \textbf{0.25--0.94} \\
\bottomrule
\end{tabular}
\end{table}

\subsection{Platoon Composition and Scenarios}
\label{sec:platoons}

Each simulated platoon consists of one prescribed leader following an empirical OpenACC trajectory and $N=21$ ACC-equipped follower vehicles, indexed $i=0,\dots,N-1$ in order of increasing distance behind the leader. The first follower, $i=0$, is designated as the attacked vehicle. The remaining $N_{\mathrm{d}}=20$ vehicles form the downstream set $\mathcal{D}=\{1,\dots,20\}$ and are used to observe how the resulting disturbance propagates through the platoon. All vehicles are modeled using the IDM~\cite{treiber2000congested}, with the EV- and ICEV-based parameterizations introduced in Section~\ref{sec:models} and summarized in Table~\ref{tab:idm_params}. Each vehicle has a length of 4.5\,m, and the platoon is simulated at 10\,Hz (i.e., 0.1\,s time steps).

All followers are initialized at the leader's initial speed and at the equilibrium spacing given by Equation~\eqref{eq:idm-equilibrium-gap}, evaluated with each vehicle's own IDM parameterization. The parameters $s_{0}$, $\tau$, $v_{0}$ and $\delta$ differ between the two parameterizations, so EV and ICEV platoons begin at different initial spacings, each from its own equilibrium. %

The attack is applied after a burn-in period defined as $9\%$ of the trajectory duration, during which the platoon adjusts to variation in the prescribed leader speed before any attack signal is applied. A sensitivity analysis across burn-in fractions ranging from $5\%$ to $30\%$ leaves the ordering of the four scenarios unchanged, with median aggregate ASV varying by at most $10\%$, so the reported conclusions do not depend on this choice. 9\% is selected as an intermediate burn-in fraction within the tested range. 

\begin{figure}[pos=tp!]
    \centering
    \begin{subfigure}[b]{0.48\linewidth}
        \centering
        \includegraphics[width=\linewidth]{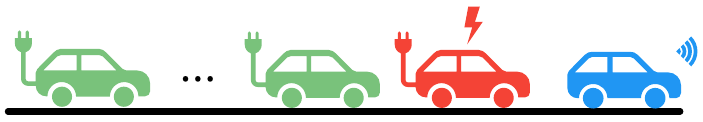}
        \caption{\Scen{EV}{EV}}
        \label{fig:sim_setup_a}
    \end{subfigure}
    \hfill
    \begin{subfigure}[b]{0.48\linewidth}
        \centering
        \includegraphics[width=\linewidth]{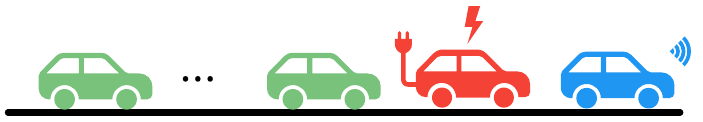}
        \caption{\Scen{EV}{ICEV}}
        \label{fig:sim_setup_b}
    \end{subfigure}
    \\[6pt]
    \begin{subfigure}[b]{0.48\linewidth}
        \centering
        \includegraphics[width=\linewidth]{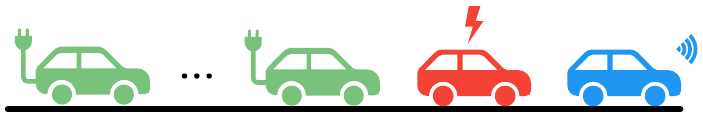}
        \caption{\Scen{ICEV}{EV}}
        \label{fig:sim_setup_c}
    \end{subfigure}
    \hfill
    \begin{subfigure}[b]{0.48\linewidth}
        \centering
        \includegraphics[width=\linewidth]{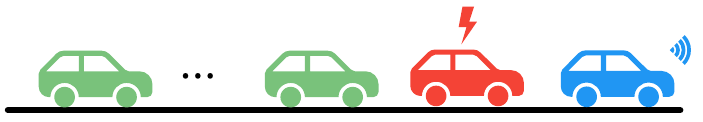}
        \caption{\Scen{ICEV}{ICEV}}
        \label{fig:sim_setup_d}
    \end{subfigure}
    \caption{Simulation scenarios obtained by independently varying the propulsion type of the attacked vehicle and the following platoon. The prescribed leader (blue) follows an empirical OpenACC trajectory, the first follower (red, marked with a lightning bolt) is subjected to the false-acceleration attack, and the remaining 20 follower vehicles (green) propagate the resulting disturbance downstream. Plug symbols denote EVs; vehicles without a plug are ICEVs.}
    \label{fig:sim_setup}
\end{figure}

Four scenarios are constructed by independently varying the propulsion type of the attacked vehicle and that of the following platoon. Each scenario is labeled $\mathcal{A}_{p}$--$\mathcal{N}_{q}$. Here $\mathcal{A}$ denotes the attacked vehicle ($i=0$), $\mathcal{N}$ denotes the non-attacked vehicles that form the following platoon $\mathcal{D}$, and the subscripts $p,q\in\{\mathrm{EV},\mathrm{ICEV}\}$ give their respective propulsion types. The four scenarios are \Scen{EV}{EV} (an attacked EV followed by an EV platoon), \Scen{EV}{ICEV} (an attacked EV followed by an ICEV platoon), \Scen{ICEV}{EV} (an attacked ICEV followed by an EV platoon), and \Scen{ICEV}{ICEV} (an attacked ICEV followed by an ICEV platoon). This $2\times2$ factorial design distinguishes two separate effects: (i) whether the propulsion type of the attacked vehicle influences its response to the injected perturbation, and (ii) whether the propulsion type of the following platoon influences the downstream propagation of the resulting disturbance. A schematic of the four simulation scenarios is shown in Fig.~\ref{fig:sim_setup}. To represent mixed traffic, the EV share of the following platoon is also varied from 0 to 100\% in 5 percentage point increments, with the propulsion type of the attacked vehicle held fixed. This sweep is run both with and without the attack.

\subsection{Attack Settings}
\label{sec:attack} 

As discussed in Section~\ref{sec:attack-taxonomy}, the cyberattack is implemented as a stochastic false-acceleration attack applied directly to the acceleration command of the designated attacked vehicle. The perturbation $\varepsilon_i^t$ in Eq.~\eqref{eq:false_acceleration} is drawn from a zero-mean Gaussian distribution with standard deviation $\sigma$.

 The attack intensity is set to $\sigma=5~\mathrm{m/s^2}$, following the Gaussian false-acceleration formulation adopted in prior ACC cybersecurity research~\cite{li2024detecting}. This value produces a disturbance pronounced enough to compare downstream propagation across the four platoon configurations shown in Fig.~\ref{fig:sim_setup}. The perturbation has zero mean and therefore introduces no directional bias. The attacked acceleration command is not bounded, so the same perturbation reaches EV- and ICEV-based vehicles without being reshaped by vehicle-specific limits. Speed is constrained to $[0, v_0]$ to prevent reversing and to keep each vehicle within the speed range of its IDM parameterization. Over the attack window, the commanded acceleration of the attacked vehicle has a standard deviation of about $5.1~\mathrm{m/s^2}$. To test sensitivity to the attack intensity, the simulations are also repeated at $\sigma = 1$ and $3~\mathrm{m/s^2}$ and with no attack ($\sigma = 0$).

The attack begins at the end of the burn-in period (Section~\ref{sec:platoons}) and continues until the end of the trajectory. Each simulation run uses a recorded random seed, allowing the injected noise sequence to be reproduced exactly.

\subsection{Evaluation Metrics}
\label{sec:metrics}

Platoon performance is evaluated using two complementary classes of metrics. Time-to-collision (TTC) characterizes the safety consequences associated with the cyberattack, while average speed variation (ASV) quantifies the empirical disturbance response of vehicles at different platoon positions. The ASV results are interpreted together with the local string-stability analysis presented in Section~\ref{sec:stability-analysis}.

Safety risk is measured using TTC, which represents the time until a rear-end collision would occur if the current vehicle states are maintained. TTC is a widely used surrogate measure of rear-end collision risk~\cite{hu2023autonomous,li2020analysis}. A finite TTC exists only when the following vehicle is closing on the vehicle ahead, which by Equation~\eqref{eq:relative_speed} corresponds to $\Delta v_i^t < 0$. The TTC calculation is given by

\begin{equation}\label{eq:ttc}
    \text{TTC}_{i}^t =
    \begin{cases}
       -\dfrac{s_i^t}{\Delta v_i^t},  & ~\text{if}~ \Delta v_i^t < 0, \\[6pt]
       \infty,  & ~\text{otherwise}.
    \end{cases}
\end{equation}

Because raw TTC counts depend on trajectory length, safety-critical exposure is summarized as the proportion of vehicle--time observations with TTC below a threshold $T$, as shown in Equation~\eqref{eq:ttc_exposure}:

\begin{equation}\label{eq:ttc_exposure}
    P(T) =
    \frac{c_{\mathrm{crit}}(T)}
         {c_{\mathrm{total}}},
\end{equation}

where $c_{\mathrm{crit}}(T)$ is the number of vehicle--time observations with $\mathrm{TTC}<T$, and $c_{\mathrm{total}}$ is the total number of evaluated vehicle--time observations. Exposure is evaluated at thresholds ranging from $2.0$ to $5.0~\mathrm{s}$ in $0.5~\mathrm{s}$ increments. TTC exposure is computed over the $N_{\mathrm{d}}=20$ downstream followers in $\mathcal{D}$. The attacked vehicle is excluded from both metrics so that all reported quantities are defined over the same set of vehicles. 

The primary disturbance-response metric is the ASV, which measures the time-normalized deviation of each vehicle's speed ($v_i^t$) from the mean speed of the prescribed leader ($\bar{v}$) over the analysis window. For vehicle $i$ over the interval $[t_1,t_2]$, the ASV is computed as

\begin{equation}\label{eq:asv}
\mathrm{ASV}_i
=
\frac{1}{t_2-t_1}
\int_{t_1}^{t_2}
\left|
v_i^t-\bar{v}
\right|
\,dt.
\end{equation}

The ASV is similarly evaluated for the $N_{\mathrm{d}}=20$ downstream followers in $\mathcal{D}$. The analysis window runs from the end of the burn-in period ($t_1$) to the end of the trajectory ($t_2$), and $\bar{v}$ is taken over the same window. One ASV value is therefore obtained for each downstream vehicle in each simulation run. These values are used in two ways. First, they are pooled across all downstream vehicles and all $M$ empirical leader trajectories to give $N_{\mathrm{d}} \times M = 240$ observations per scenario and support a scenario-level comparison of disturbance magnitude. Second, they can be grouped by platoon position to show how disturbance magnitude evolves along the platoon. Where scenarios are compared statistically, the trajectory-level aggregate ASV is used, giving $M$ paired observations per scenario so that vehicles within the same trajectory are not treated as independent. Paired differences are tested with the Wilcoxon signed-rank test. Each reported effect is the median of the $M$ paired differences, and its 95\% confidence interval (CI) is a percentile bootstrap with 10{,}000 resamples.

Although ASV is not a formal string-stability criterion, it provides an empirical measure of the downstream evolution of speed perturbations under stochastic cyberattacks. The observed ASV patterns are interpreted together with the local string-stability coefficient $\lambda_2$ presented in Section~\ref{sec:stability-analysis}.

\section{Results}
\label{sec:results}

This section presents simulation outcomes across the four attack scenarios, \Scen{EV}{EV}, \Scen{EV}{ICEV}, \Scen{ICEV}{EV}, and \Scen{ICEV}{ICEV}. We first examine safety-critical outcomes using TTC thresholds (Section~\ref{sec:results-ttc}) to demonstrate the practical consequences of the observed asymmetry. We then compare aggregate ASV across scenarios (Section~\ref{sec:results-asv-agg}) and ASV by platoon position (Section~\ref{sec:results-asv-position}) to characterize how disturbances propagate through the platoon. Finally, we test sensitivity to the attack intensity (Section~\ref{sec:results-sigma}) and vary the EV share of the following platoon (Section~\ref{sec:results-penetration}). These empirical findings are interpreted together with the local string-stability analysis presented in Section~\ref{sec:stability-analysis}.

\subsection{Representative Trajectory Responses}
\label{sec:results-trajectory}

\begin{figure}[pos=tp!]
    \centering
    \begin{subfigure}[b]{0.49\linewidth}
        \includegraphics[width=\linewidth]{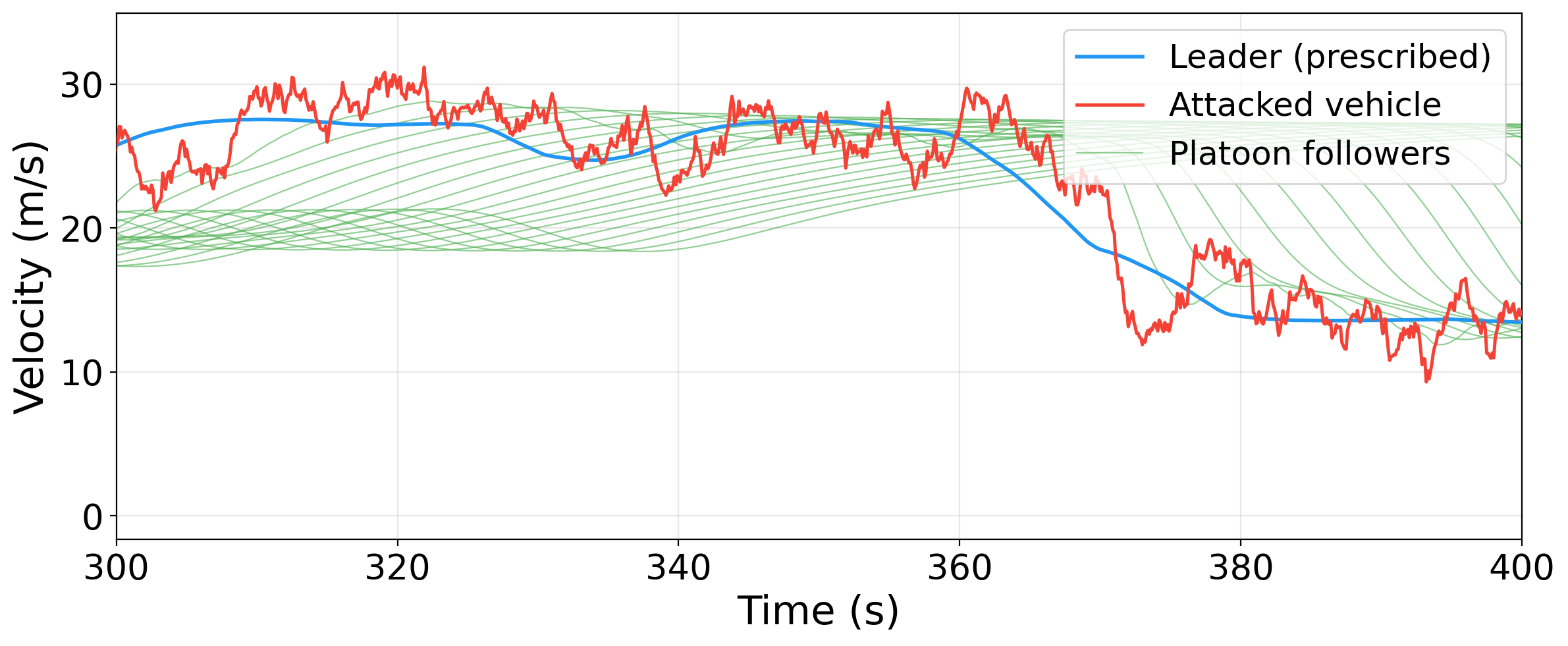}
        \caption{\Scen{EV}{EV}}
        \label{fig:vel_a}
    \end{subfigure}
    \hfill
    \begin{subfigure}[b]{0.49\linewidth}
        \includegraphics[width=\linewidth]{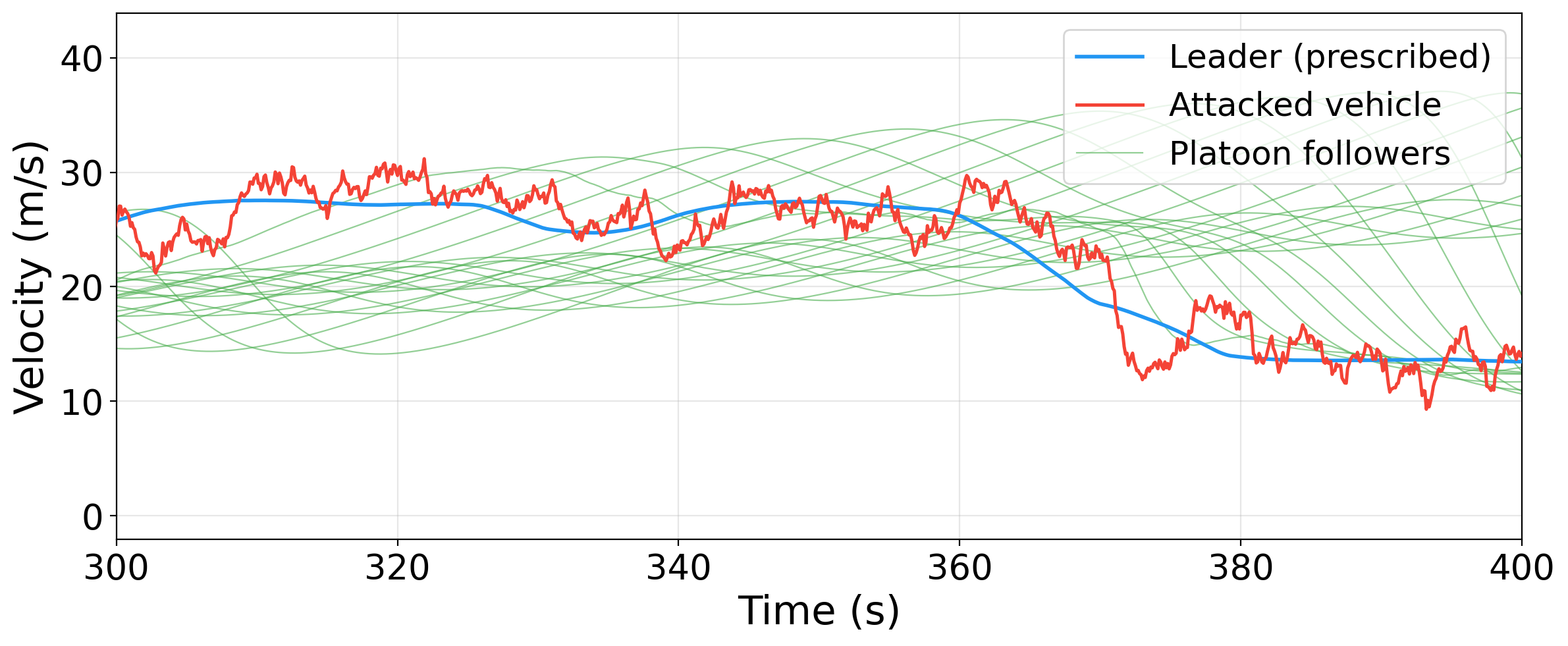}
        \caption{\Scen{EV}{ICEV}}
        \label{fig:vel_b}
    \end{subfigure}

    \begin{subfigure}[b]{0.49\linewidth}
        \includegraphics[width=\linewidth]{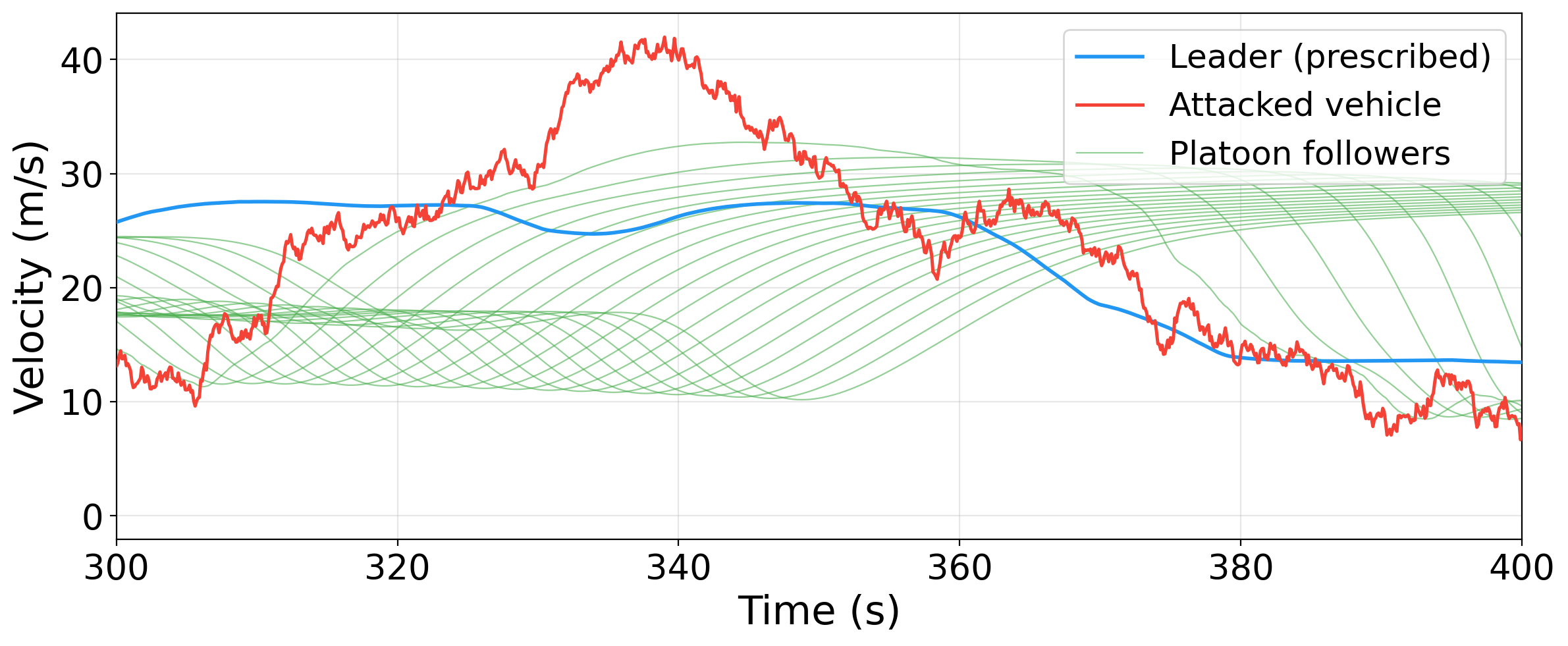}
        \caption{\Scen{ICEV}{EV}}
        \label{fig:vel_c}
    \end{subfigure}
    \hfill
    \begin{subfigure}[b]{0.49\linewidth}
        \includegraphics[width=\linewidth]{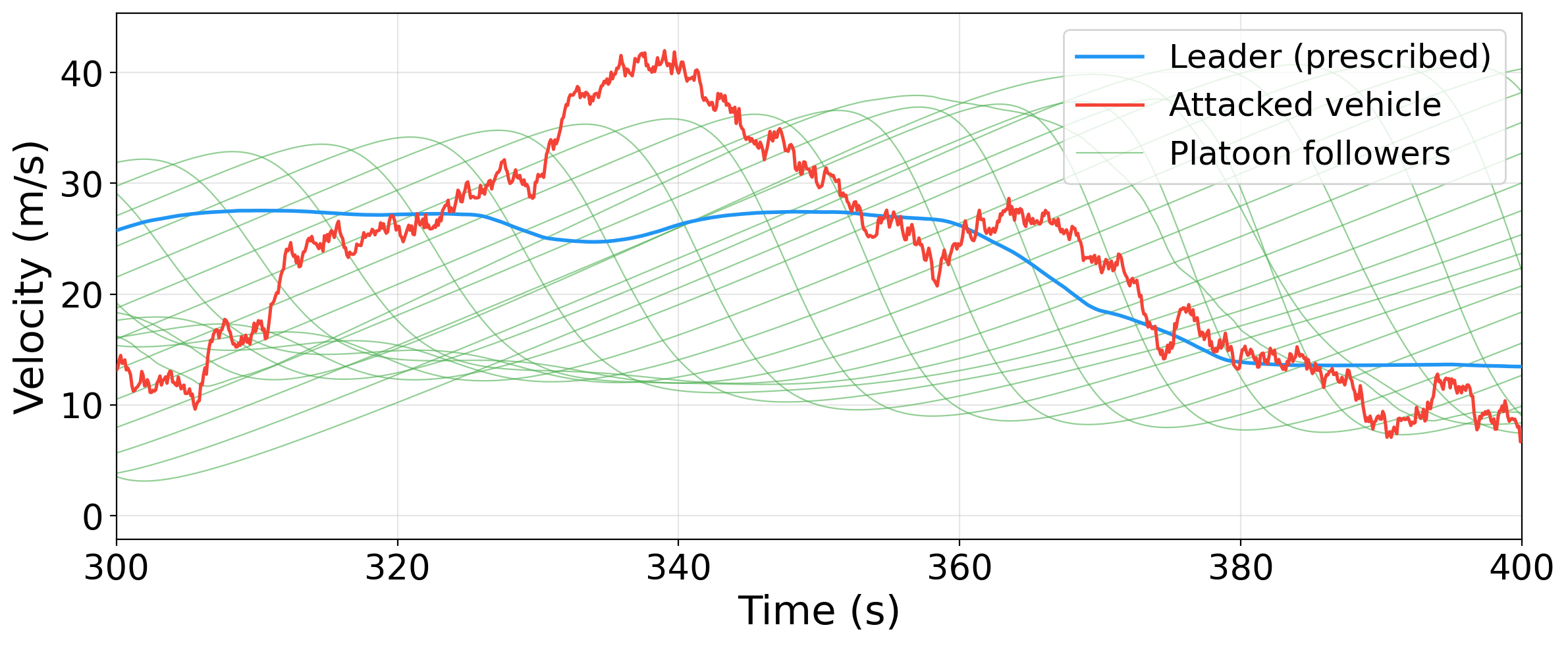}
        \caption{\Scen{ICEV}{ICEV}}
        \label{fig:vel_d}
    \end{subfigure}

    \caption{Velocity responses under the four simulation scenarios for one representative OpenACC leader trajectory ($t=300$--$400$\,s). The prescribed leader (blue) and the injected attack realization are identical across all scenarios. The attacked vehicle is shown in red, and the downstream followers are shown in green.}
    \label{fig:velocity_scenarios}
\end{figure}

Before presenting the quantitative comparisons, Fig.~\ref{fig:velocity_scenarios} provides an illustrative example of the velocity responses under the four attack scenarios using the same empirical leader trajectory and identical attack realization. The interval shown is chosen so that the platoon response is fully developed. For this trajectory the burn-in period ends at $203.7\,\mathrm{s}$, and the disturbance reaches the last follower roughly $46\,\mathrm{s}$ later (as discussed in Section~\ref{sec:data}), so the response is fully developed well before $300\,\mathrm{s}$. The same $100\,\mathrm{s}$ interval is applied to all four panels. In all four scenarios, the attacked vehicle (red) exhibits substantial speed fluctuations following the injected false-acceleration attack, while the downstream followers (green) respond according to their respective car-following dynamics. Despite identical leader trajectories and attack realizations, the downstream evolution of the disturbance differs noticeably among the four scenarios, suggesting that the follower-platoon composition plays a dominant role in disturbance propagation. %

\subsection{Safety-Critical Events by Scenario}
\label{sec:results-ttc}

\begin{figure}[pos=tp!]
    \centering
    \includegraphics[width=0.85\textwidth]{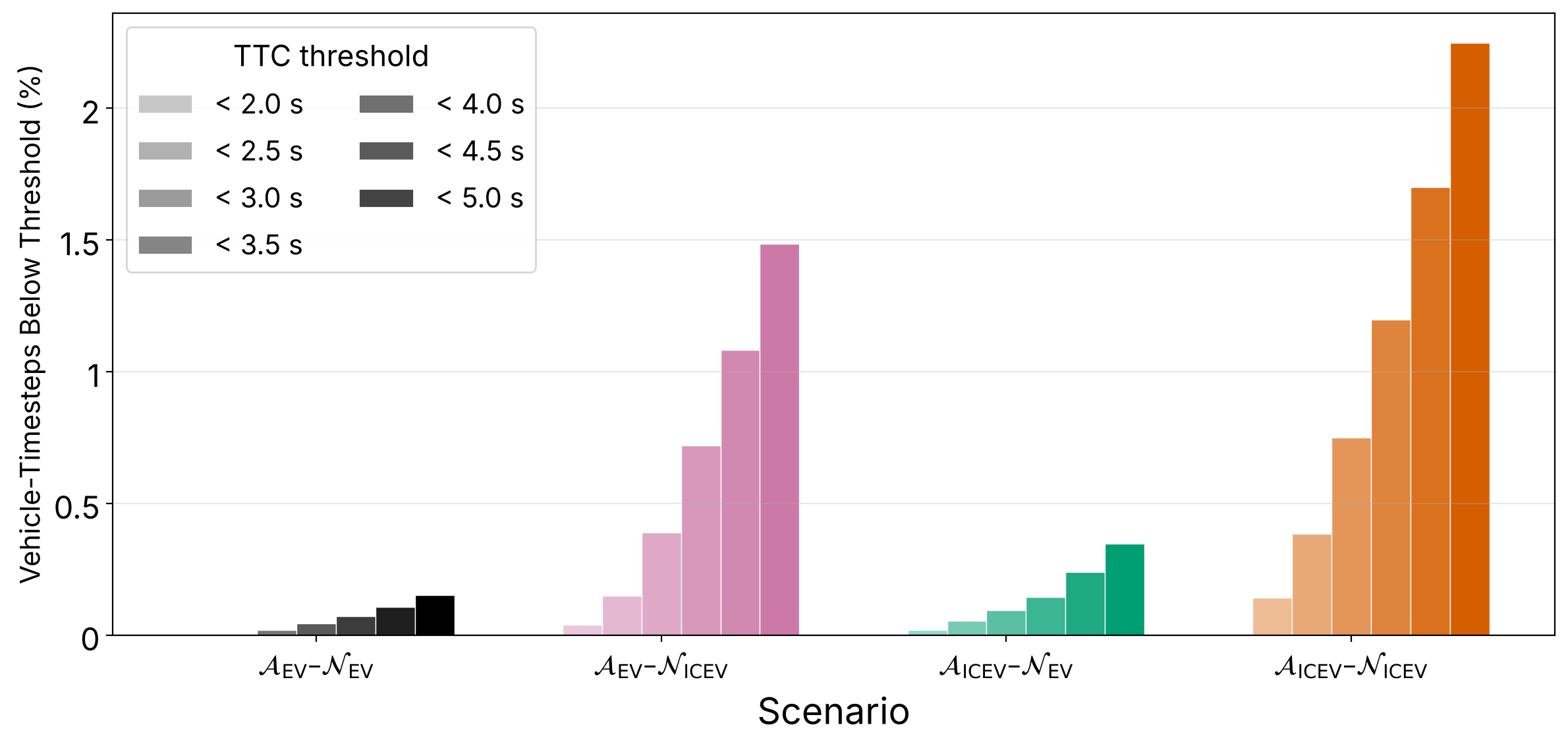}
    \caption{Percentage of vehicle--time observations with time-to-collision (TTC) below each threshold, by scenario, pooled across the $N_{\mathrm{d}}=20$ downstream followers and all $M=12$ empirical leader trajectories.}
    \label{fig:ttc_events}
\end{figure}

To evaluate the safety consequences of the false-acceleration attack, TTC exposure is quantified as the percentage of vehicle--time observations with TTC below a prescribed threshold. Figure~\ref{fig:ttc_events} summarizes the TTC exposure for thresholds ranging from 2.0~s to 5.0~s, and Table~\ref{tab:ttc_events} displays the corresponding numerical values.

Across TTC thresholds of 2.5~s and above, \Scen{ICEV}{ICEV} consistently exhibits the highest TTC exposure, followed by \Scen{EV}{ICEV}. In contrast, the two \Nor{EV} scenarios exhibit substantially lower TTC exposure. At the 5.0~s threshold, TTC exposure reaches 2.25\% in \Scen{ICEV}{ICEV}, compared with 0.151\% in \Scen{EV}{EV}, a difference of more than an order of magnitude.

At the strictest threshold of 2.0~s, safety-critical events are essentially absent in all four scenarios, with at most 14 occurrences among 2,813,900 vehicle--time observations per scenario and exactly zero occurrences in \Scen{EV}{ICEV}. Differences among scenarios at this threshold are therefore not interpretable, and the discussion below is restricted to thresholds of 2.5~s and above.

Statistical significance is assessed by computing TTC exposure separately for each empirical leader trajectory, giving $M=12$ paired observations per scenario, and applying a Wilcoxon signed-rank test. At the 5.0~s threshold, all four pairwise contrasts are significant. Changing the following platoon from \Nor{EV} to \Nor{ICEV} gives $p=0.0005$ for both attacked-vehicle types. Changing the attacked vehicle from \Att{EV} to \Att{ICEV} gives $p=0.0005$ with an \Nor{ICEV} platoon and $p=0.001$ with an \Nor{EV} platoon. The same pattern holds at the 3.0~s threshold. There, the follower-platoon contrasts give $p=0.002$ under \Att{EV} and $p=0.0005$ under \Att{ICEV}, and the attacked-vehicle contrasts give $p=0.027$ under \Nor{EV} and $p=0.0005$ under \Nor{ICEV}. The median differences are smaller for the attacked-vehicle contrasts, at 0.17 and 0.68 percentage points at the 5.0~s threshold, than for the follower-platoon contrasts, at 1.10 and 1.88 points. The propulsion type of the following platoon therefore separates the scenarios more strongly than that of the attacked vehicle.

\begin{table}[pos=tp!]
    \centering
    \caption{Percentage of vehicle--time observations below each TTC threshold, by scenario.}
    \label{tab:ttc_events}
    \begin{tabular}{lcccc}
        \toprule
        \textbf{TTC Threshold}
        & \Scen{EV}{EV}
        & \Scen{EV}{ICEV}
        & \Scen{ICEV}{EV}
        & \Scen{ICEV}{ICEV} \\
        \midrule
        $< 2.0$~s & 0.0001\% & 0.0000\% & 0.0005\% & 0.0001\% \\
        $< 2.5$~s & 0.0006\% & 0.0396\% & 0.0201\% & 0.1430\% \\
        $< 3.0$~s & 0.0208\% & 0.1509\% & 0.0545\% & 0.3850\% \\
        $< 3.5$~s & 0.0450\% & 0.3889\% & 0.0956\% & 0.7491\% \\
        $< 4.0$~s & 0.0731\% & 0.7202\% & 0.1458\% & 1.1978\% \\
        $< 4.5$~s & 0.1064\% & 1.0818\% & 0.2395\% & 1.7010\% \\
        $< 5.0$~s & 0.1511\% & 1.4853\% & 0.3480\% & 2.2495\% \\
        \bottomrule
    \end{tabular}
\end{table}

Across the practically relevant TTC thresholds, the scenario ranking is determined primarily by the propulsion type of the following platoon rather than that of the attacked vehicle. Both \Nor{ICEV} scenarios exhibit substantially higher TTC exposure than both \Nor{EV} scenarios, regardless of whether the attacked vehicle is \Att{EV} or \Att{ICEV}. TTC exposure therefore demonstrates that the differences among the four scenarios have meaningful safety consequences. However, TTC alone does not identify the disturbance-propagation mechanism underlying these differences. The following sections examine the magnitude and downstream evolution of the attack-induced disturbances using aggregate and position-dependent ASV.

\subsection{Aggregate ASV by Scenario}
\label{sec:results-asv-agg}

\begin{figure}[pos=tp!]
    \centering
    \includegraphics[width=0.85\textwidth]{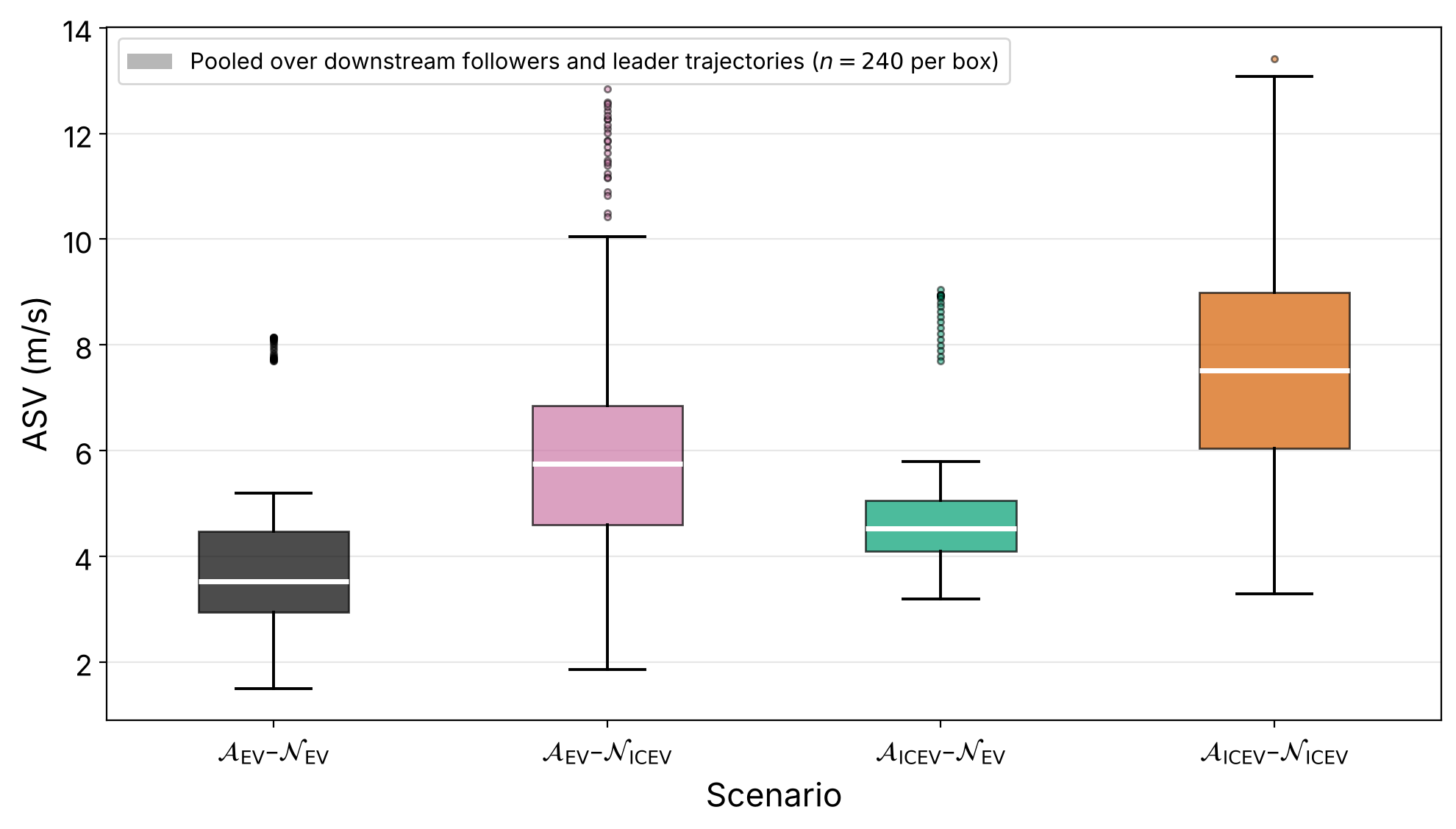}
    \caption{Distribution of average speed variation (ASV) for each scenario. Each observation is the ASV of one downstream follower on one empirical leader trajectory, so each box pools $N_{\mathrm{d}} \times M = 240$ observations. The attacked vehicle is excluded. Boxes indicate the interquartile range, the horizontal line denotes the median, whiskers extend to 1.5 times the interquartile range, and circles indicate outliers.}
    \label{fig:asv_summary}
\end{figure}

Figure~\ref{fig:asv_summary} summarizes the distribution of ASV for each scenario. Median ASV is lowest in \Scen{EV}{EV} (3.52~m/s) and \Scen{ICEV}{EV} (4.52~m/s), and substantially higher in \Scen{EV}{ICEV} (5.75~m/s) and \Scen{ICEV}{ICEV} (7.52~m/s). The interquartile ranges exhibit the same ordering, widening from 2.94--4.47~m/s in \Scen{EV}{EV} to 6.05--8.98~m/s in \Scen{ICEV}{ICEV}. Both \Nor{ICEV} scenarios also exhibit heavier upper tails, reaching maxima of 12.85~m/s and 13.41~m/s compared with 8.15~m/s and 9.04~m/s in the \Nor{EV} scenarios.

As observed for TTC exposure, the primary separation among the ASV distributions is associated with the follower-platoon composition rather than the attacked vehicle type. The two \Nor{EV} scenarios exhibit similar ASV distributions despite different attacked vehicle types, as do the two \Nor{ICEV} scenarios. These results indicate that the overall magnitude of the attack-induced disturbance depends predominantly on how the following platoon responds to the injected perturbation rather than on the propulsion type of the attacked vehicle.

Scenarios are compared statistically using the trajectory-level aggregate ASV, which gives $M=12$ paired observations per scenario and avoids treating vehicles within the same trajectory as independent. Under a Wilcoxon signed-rank test, changing the following platoon from \Nor{EV} to \Nor{ICEV} raises aggregate ASV by a median of 1.82~m/s under \Att{EV} (95\% CI 1.67 to 2.29, $p=0.0005$) and 2.75~m/s under \Att{ICEV} (95\% CI 2.19 to 3.10, $p=0.0005$). The corresponding contrasts for the attacked vehicle type are smaller, at 1.00~m/s (95\% CI 0.69 to 1.28, $p=0.0005$) and 1.55~m/s (95\% CI 1.01 to 1.84, $p=0.0005$), roughly half the magnitude of the follower-platoon contrasts. The effect of the following platoon is therefore larger than the effect of the attacked vehicle, though both are significant. %

\subsection{ASV by Platoon Position: Evidence of Asymmetric Amplification}
\label{sec:results-asv-position}

\begin{figure}[pos=tp!]
    \centering
    \begin{subfigure}[b]{0.48\linewidth}
        \centering
        \includegraphics[width=\linewidth]{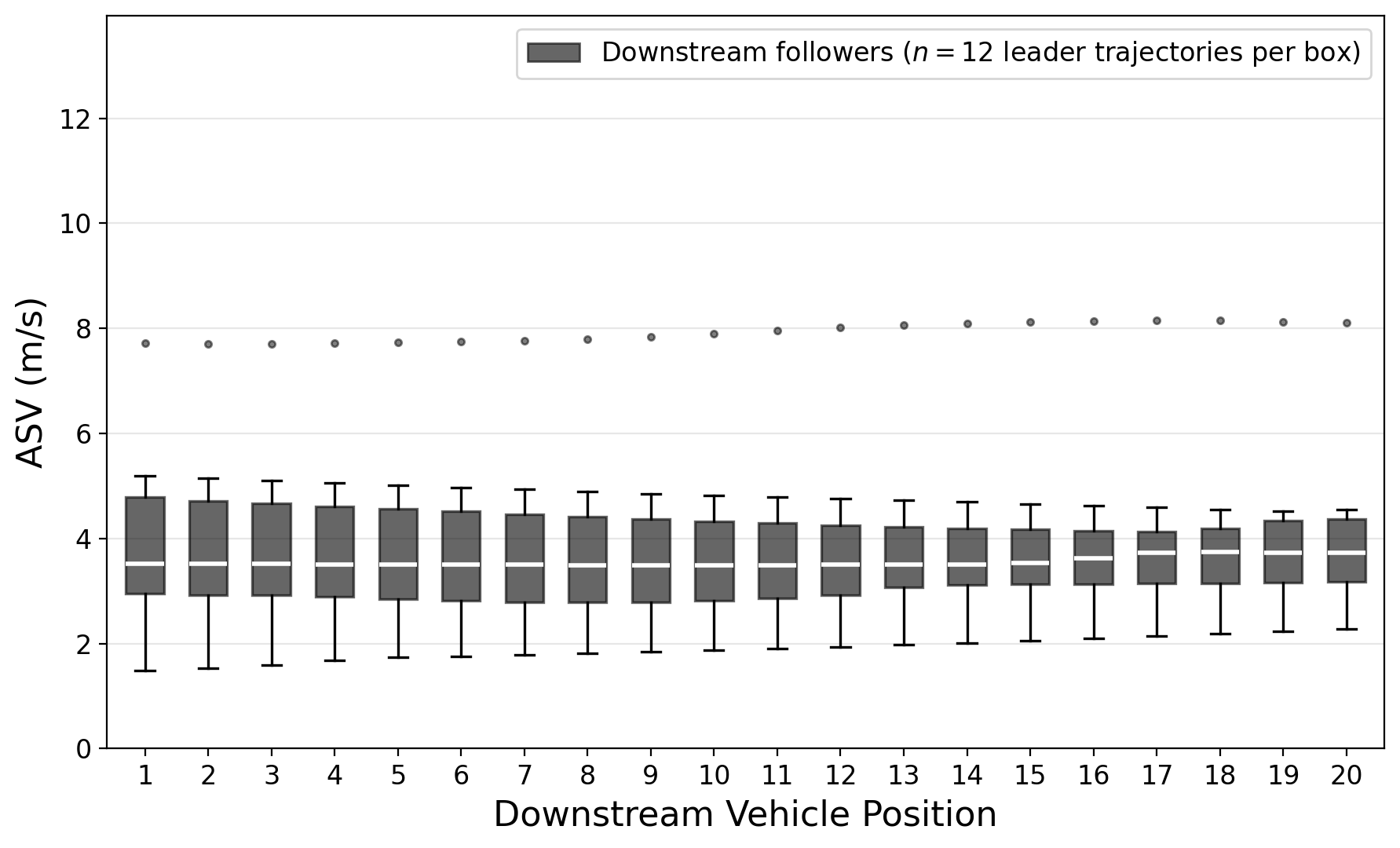}
        \caption{\Scen{EV}{EV}}
        \label{fig:asv_position_a}
    \end{subfigure}
    \hfill
    \begin{subfigure}[b]{0.48\linewidth}
        \centering
        \includegraphics[width=\linewidth]{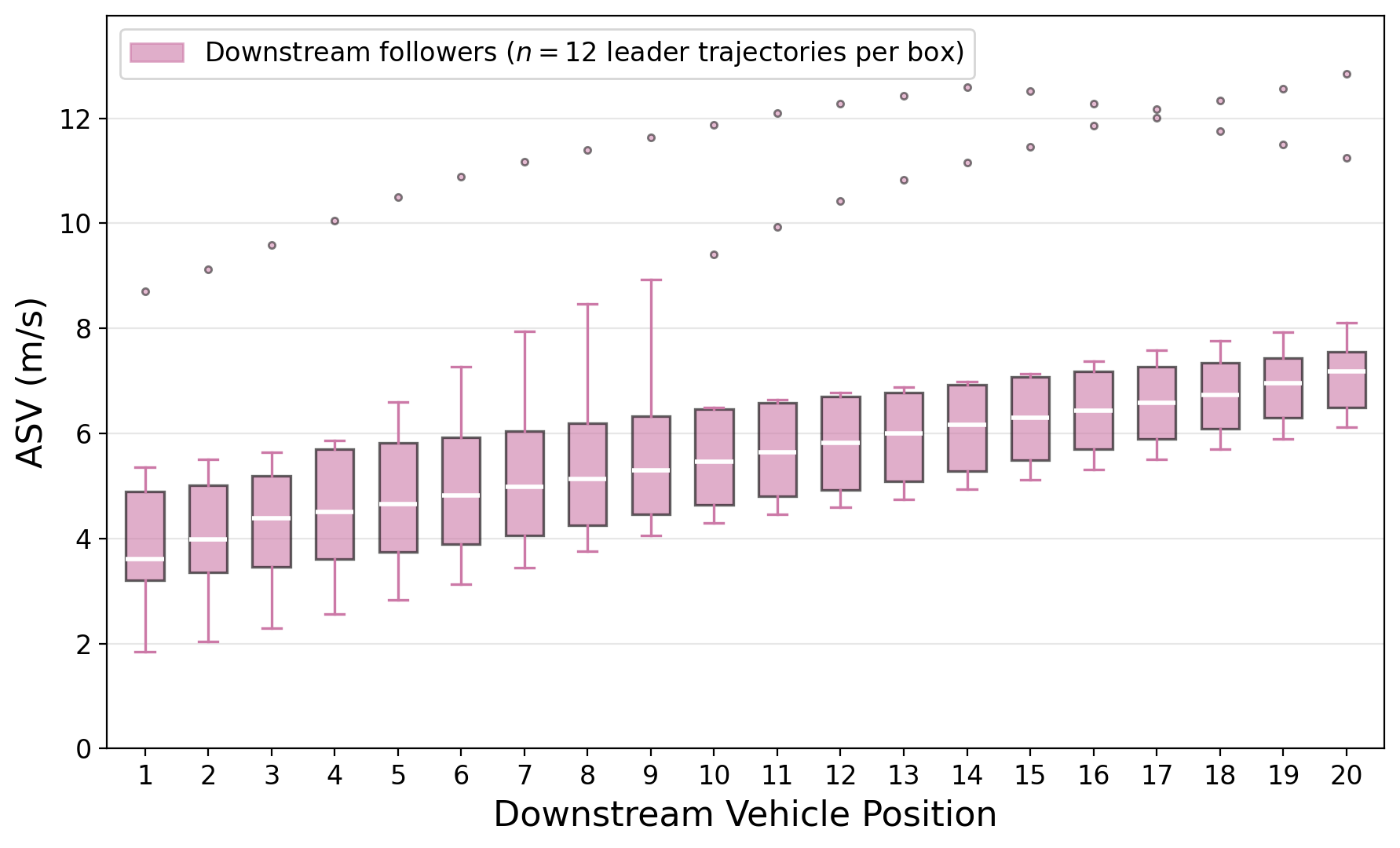}
        \caption{\Scen{EV}{ICEV}}
        \label{fig:asv_position_b}
    \end{subfigure}
    \\[6pt]
    \begin{subfigure}[b]{0.48\linewidth}
        \centering
        \includegraphics[width=\linewidth]{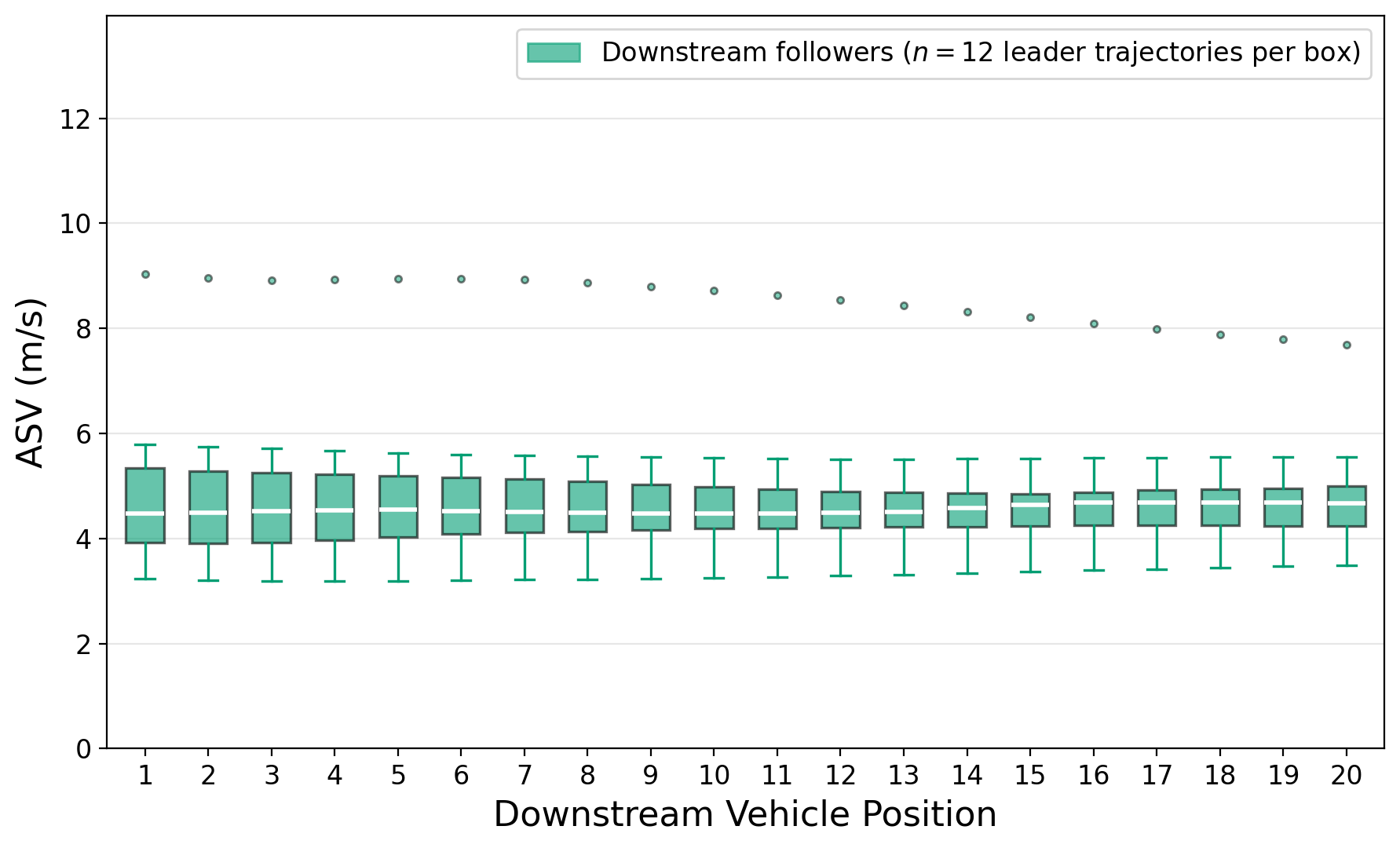}
        \caption{\Scen{ICEV}{EV}}
        \label{fig:asv_position_c}
    \end{subfigure}
    \hfill
    \begin{subfigure}[b]{0.48\linewidth}
        \centering
        \includegraphics[width=\linewidth]{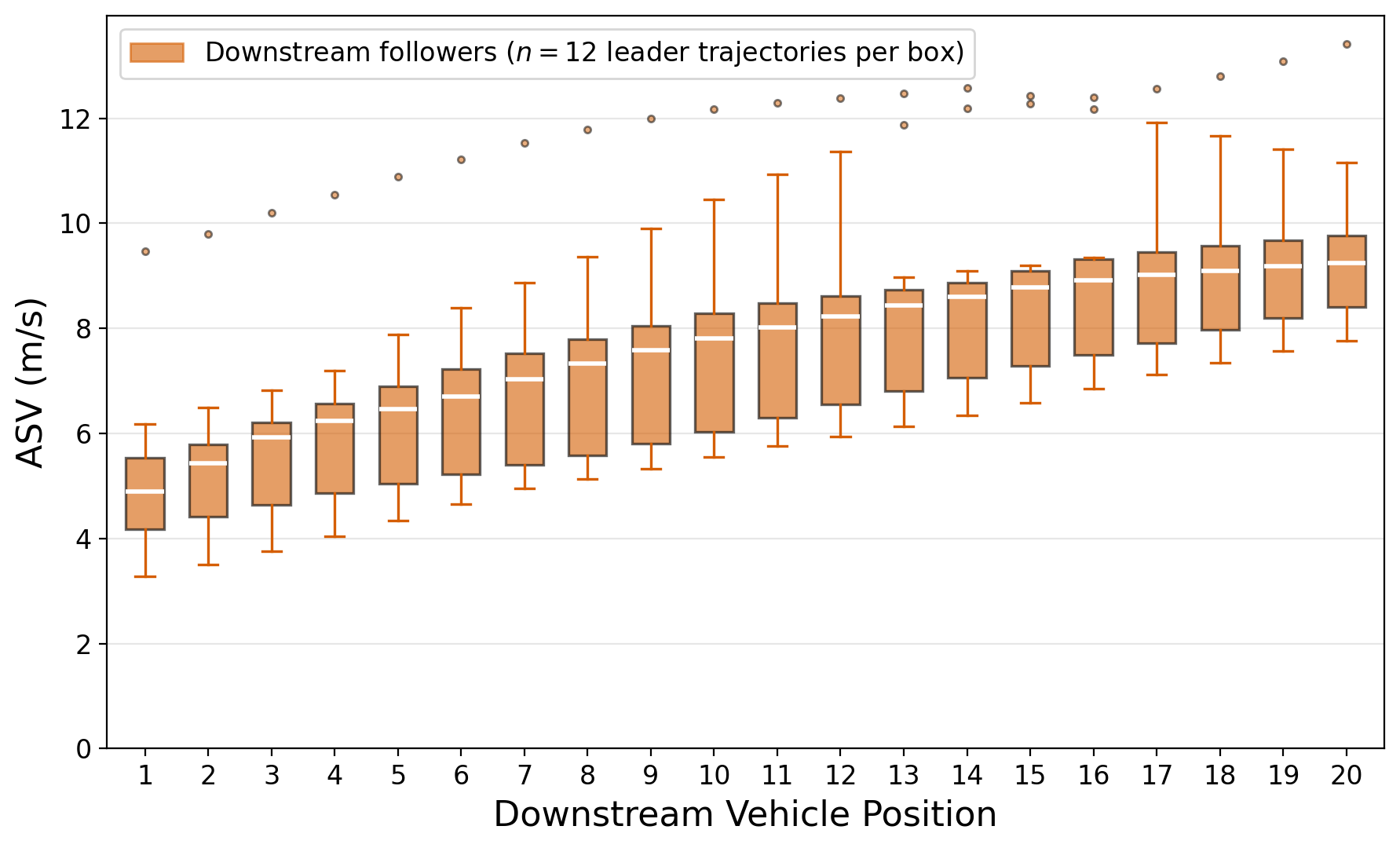}
        \caption{\Scen{ICEV}{ICEV}}
        \label{fig:asv_position_d}
    \end{subfigure}
    \caption{Distribution of average speed variation (ASV) by downstream vehicle position for each scenario. Vehicle indices run from 1 to $N_{\mathrm{d}}=20$, where index 1 is the follower immediately behind the attacked vehicle. The attacked vehicle itself is excluded. Each box pools $M=12$ observations, one per empirical leader trajectory. All panels share identical axis limits. Boxes indicate the interquartile range, the horizontal line denotes the median, whiskers extend to 1.5 times the interquartile range, and circles indicate outliers.}
    \label{fig:asv_position}
\end{figure}

While Section~\ref{sec:results-asv-agg} demonstrates that aggregate ASV differs substantially across scenarios, it does not reveal how these differences develop along the platoon. Figure~\ref{fig:asv_position} therefore disaggregates ASV by vehicle position.

In the \Nor{EV} scenarios, the median ASV remains nearly constant along the platoon, rising only from 3.52 to 3.73~m/s in \Scen{EV}{EV} and from 4.48 to 4.67~m/s in \Scen{ICEV}{EV} between the first and the twentieth downstream follower, corresponding to growth factors of 1.06 and 1.04. In contrast, the \Nor{ICEV} scenarios exhibit a steady increase in both median ASV and distributional spread with downstream position, rising from 3.61 to 7.18~m/s in \Scen{EV}{ICEV} and from 4.89 to 9.25~m/s in \Scen{ICEV}{ICEV}, corresponding to growth factors of 1.99 and 1.89. The median disturbance therefore approximately doubles along an ICEV platoon while remaining essentially bounded along an EV platoon.

These position-dependent results demonstrate that the primary difference among the four scenarios lies in the downstream evolution of the injected disturbance rather than its initial magnitude. In the \Nor{EV} scenarios, the disturbance remains bounded as it propagates downstream, whereas the \Nor{ICEV} scenarios exhibit progressive disturbance amplification across successive followers. This empirical propagation pattern is consistent with the local string-stability characteristics discussed in Section~\ref{sec:stability-analysis}.

\subsection{Sensitivity to Attack Intensity}
\label{sec:results-sigma}

All results reported above use an attack intensity of $\sigma=5~\mathrm{m/s^{2}}$. To test whether the findings depend on this choice, the full set of simulations was repeated at $\sigma=1$ and $\sigma=3~\mathrm{m/s^{2}}$. A no-attack baseline ($\sigma=0$) was also run. Every other aspect of the design was held fixed, including the leader trajectories, initial spacings, and random seeds. Table~\ref{tab:sigma_sensitivity} reports the median aggregate ASV for each condition.

Without any attack, EV platoons already produce lower ASV than ICEV platoons. This baseline difference comes from the car-following behavior of the two vehicle types responding to the empirical leader trajectories alone. It is consistent with an earlier empirical finding that ACC-enabled EV followers have smoother speed profiles, lower speed variability, and shorter spacing, leading to higher efficiency in comparison with ACC-enabled ICEVs~\cite{geffen2026safety}.

Introducing the attack raises ASV above this baseline, and the increase grows with $\sigma$. The effect is largest when the attacked vehicle is an ICEV. Between $\sigma=0$ and $\sigma=5~\mathrm{m/s^{2}}$, median aggregate ASV rises from 3.79 to 4.53~m/s in \Scen{ICEV}{EV} and from 5.58 to 7.70~m/s in \Scen{ICEV}{ICEV}. The increase is smaller when the attacked vehicle is an EV, but it is still present. A paired Wilcoxon signed-rank test across the $M=12$ leader trajectories confirms that the increase at $\sigma=5~\mathrm{m/s^{2}}$ is significant in all four scenarios ($p<0.001$). %

At every value of $\sigma$, the ICEV platoon produces roughly 1.5 to 1.7 times the median aggregate ASV of the EV platoon. When the attacked vehicle is an ICEV, median aggregate ASV at $\sigma=5~\mathrm{m/s^{2}}$ is 20\% higher than the no-attack baseline in the EV platoon and 38\% higher in the ICEV platoon. An EV platoon therefore moderates the effect of the attack but does not remove it.

\begin{table}[pos=tp!]
\centering
\caption{Sensitivity of average speed variation (ASV) to attack intensity $\sigma$ (m/s\textsuperscript{2}). The $\sigma=0$ column is the no-attack baseline. Each value aggregates the $N_{\mathrm{d}}=20$ downstream followers over the $M=12$ empirical leader trajectories. The attacked vehicle is \Att{EV} in the upper block and \Att{ICEV} in the lower block.}
\label{tab:sigma_sensitivity}
\begin{tabular}{lcccc}
\toprule
 & \multicolumn{4}{c}{\textbf{Median aggregate ASV (m/s)}} \\
\cmidrule(lr){2-5}
\textbf{Scenario} & $\boldsymbol{\sigma=0}$ & $\boldsymbol{\sigma=1}$ & $\boldsymbol{\sigma=3}$ & $\boldsymbol{\sigma=5}$ \\
\midrule
\Scen{EV}{EV}     & 3.39 & 3.40 & 3.43 & 3.50 \\
\Scen{EV}{ICEV}   & 5.46 & 5.47 & 5.52 & 5.59 \\
\midrule
\Scen{ICEV}{EV}   & 3.79 & 3.74 & 3.96 & 4.53 \\
\Scen{ICEV}{ICEV} & 5.58 & 5.68 & 6.39 & 7.70 \\
\bottomrule
\end{tabular}
\end{table}

\subsection{Mixed-Traffic Penetration}
\label{sec:results-penetration} 

\begin{figure}[pos=tp!]
    \centering
    \begin{subfigure}[b]{0.49\linewidth}
        \centering
        \includegraphics[width=\linewidth]{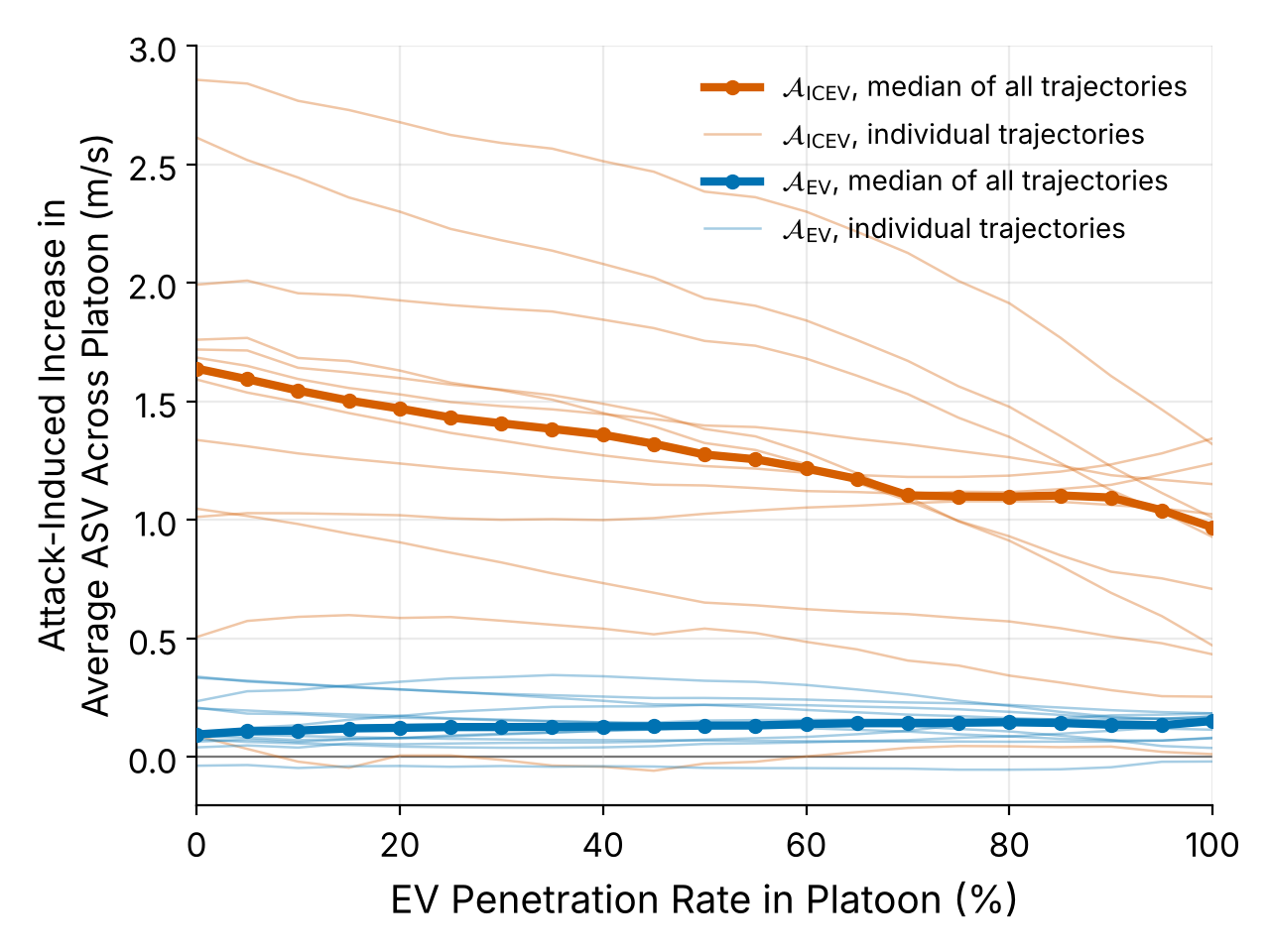}
        \caption{Increase in aggregate ASV}
        \label{fig:penetration_asv}
    \end{subfigure}
    \hfill
    \begin{subfigure}[b]{0.49\linewidth}
        \centering
        \includegraphics[width=\linewidth]{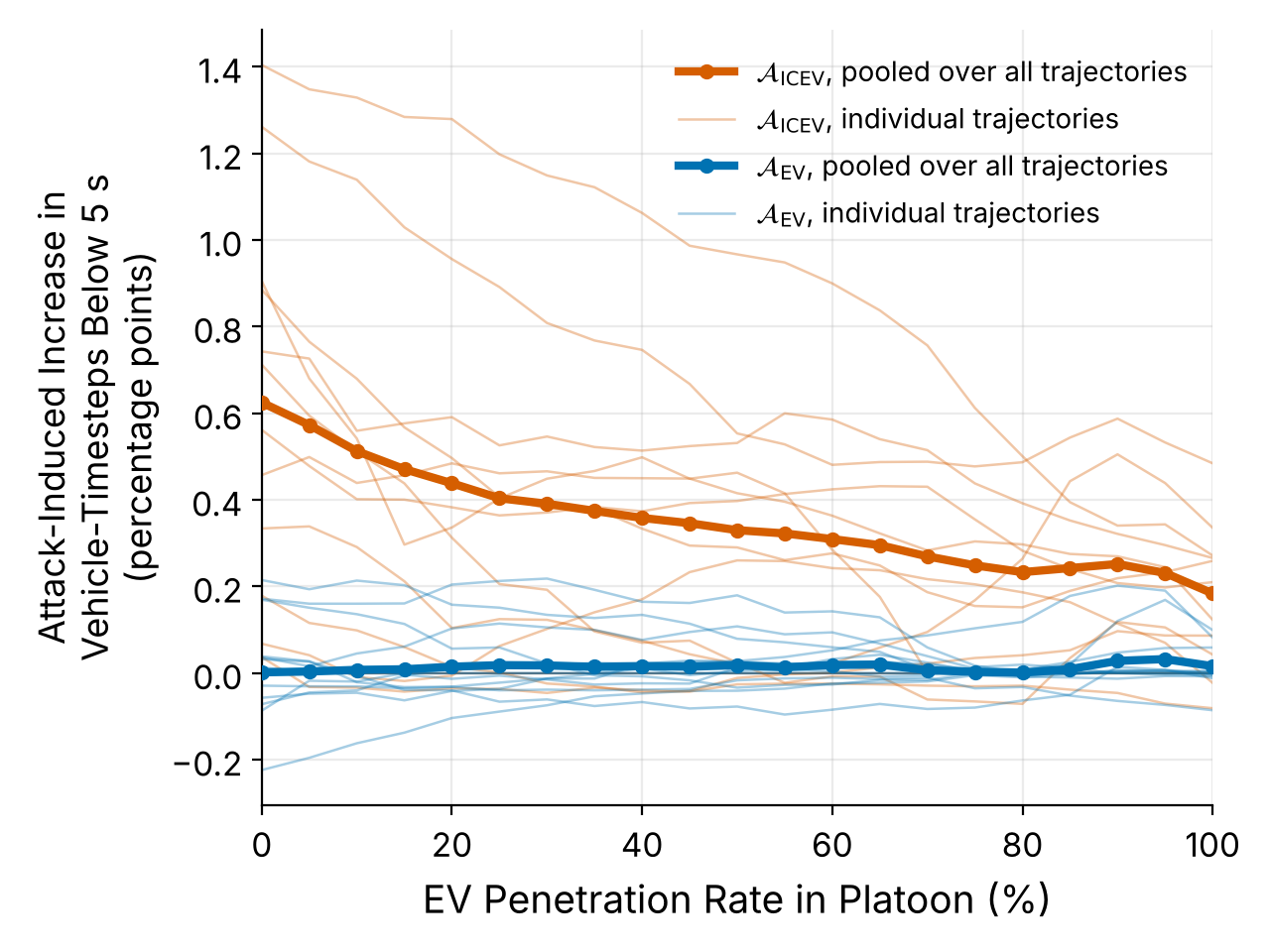}
        \caption{Increase in TTC exposure below 5.0\,s}
        \label{fig:penetration_ttc}
    \end{subfigure}
    \caption{Attack-induced increase in (a) average speed variation and (b) safety-critical TTC exposure as a function of EV penetration in the following platoon. The increase is the value at $\sigma=5~\mathrm{m/s^2}$ minus the value with no attack ($\sigma=0$) for the same leader trajectory and penetration level. Penetration is varied from 0 to 100\% in 5 percentage point increments, with the propulsion type of the attacked vehicle held fixed. Bold lines denote the median across the $M=12$ empirical leader trajectories in (a) and the value pooled over all trajectories in (b). Light lines denote individual trajectories.}
    \label{fig:penetration}
\end{figure}

The four scenarios examined above represent fully homogeneous following platoons. These bound the range of possible outcomes but do not describe the mixed traffic that fleet electrification actually produces. To connect the findings to that transition, the EV penetration rate of the following platoon is swept  from 0 to 100\%, holding the propulsion type of the attacked vehicle fixed. Fig.~\ref{fig:penetration} reports the attack-induced increase at each level, defined as the $\sigma=5~\mathrm{m/s^2}$ value minus the $\sigma=0$ value for the same leader trajectory and penetration level. This removes the baseline difference between EV and ICEV platoons that exists without any attack (Table~\ref{tab:sigma_sensitivity}).

For \Att{ICEV}, the median increase in aggregate ASV falls from 1.64~m/s in an all-ICEV platoon to 0.97~m/s in an all-EV platoon, a reduction of 41\%. The median increase is smaller in an all-EV platoon ($p=0.001$), and every penetration level from 10\% upward differs significantly from the all-ICEV platoon under a Wilcoxon signed-rank test. For \Att{EV}, the attack raises aggregate ASV by only about 0.1~m/s at every penetration level, and this increase does not change significantly with EV penetration ($p=0.42$).

The attack-induced increase in safety-critical exposure responds more strongly. For \Att{ICEV}, the increase in the share of vehicle--time observations with TTC below 5.0~s falls from 0.62 to 0.18 percentage points across the sweep, a reduction of 71\%, or about 1.7 times the proportional reduction in the ASV increase. The reduction is significant from 5\% penetration upward, and the response is front-loaded. The first 10 percentage points of EV penetration remove 0.11 percentage points of the attack-induced exposure, whereas the final 10 percentage points remove 0.07. Half of the total reduction is reached by approximately 25\% penetration. For \Att{EV}, the attack adds almost no TTC exposure at any penetration level.

\section{Discussion}
\label{sec:discussion}

The results presented in Section~\ref{sec:results} demonstrate clear differences in the traffic-level consequences of stochastic false-acceleration cyberattacks across the four ACC configurations. This section first interprets the underlying mechanisms responsible for the observed differences by relating the simulation results to the analytical string-stability analysis. It then discusses the broader implications of these findings for transportation policy and cybersecurity. 

\subsection{Interpretation of the Asymmetric Propagation}

Attack severity depends more on the propulsion type of the following platoon than on that of the attacked vehicle. Changing the following platoon shifts median aggregate ASV by about 1.8 times as much as changing the attacked vehicle (Section~\ref{sec:results-asv-agg}), and the same ordering holds for TTC exposure. The following platoon also shapes whether the disturbance grows, with median ASV growth factors of about 1.05 along an EV platoon and about 1.9 along an ICEV platoon (Section~\ref{sec:results-asv-position}). These findings suggest that cyberattack severity should not be evaluated solely by examining the immediate response of the attacked vehicle. Instead, the downstream evolution of the injected disturbance determines whether the perturbation remains localized or develops into large-scale traffic oscillations. This system-level perspective complements conventional vehicle-centric cybersecurity evaluations by emphasizing that traffic resilience emerges from interactions among multiple vehicles rather than from the attacked vehicle alone.

The simulation results are also consistent with the local string-stability characteristics presented in Section~\ref{sec:stability-analysis}. Although the analytical framework characterizes local equilibrium behavior and does not explicitly model stochastic cyberattacks, it provides a mechanistic interpretation of the observed propagation patterns. The weaker disturbance amplification exhibited by the EV-based ACC parameterization is reflected in both the analytical stability characteristics and the simulation results, whereas the stronger amplification associated with the ICEV-based ACC parameterization explains the progressively increasing disturbances observed downstream.

Taken together, these findings suggest that, for the stochastic false-acceleration attacks considered in this study, the traffic-level consequences are determined less by how disturbances are generated than by how they propagate through the surrounding traffic stream. Consequently, disturbance propagation represents the critical system-level mechanism linking individual vehicle vulnerabilities to traffic-level resilience.

\subsection{Policy Implications}
\label{sec:policy}

Section~\ref{sec:results-penetration} shows that, when an ICEV is attacked, raising the EV share of the following platoon reduces the attack-induced increase in both ASV and safety-critical TTC exposure, with about half of the TTC reduction reached by 25\% penetration. These gradients provide a quantitative reference point for fleet-transition policy. For context, EVs account for just under 10\% of new vehicle sales in the United States and roughly 5\% of the global vehicle stock (Section~\ref{sec:intro}). The local EV share of a following platoon can differ substantially from these fleet-level figures. The mixed-traffic penetration results suggest that increasing the local EV share from 10\% to 30\% is associated with a 0.14~m/s (8.9\%) reduction in the attack-induced increase in median aggregate ASV and a 23.7\% reduction in the attack-induced increase in TTC exposure. Increasing the local EV share from 10\% to 50\% is associated with a 35.6\% reduction in the TTC increase. Existing EV promotion policies are motivated primarily by emissions, energy, and consumer-welfare considerations~\cite{bas2022policy,zhao2026beyond}, and prior work has shown that sustained government support may be necessary for electrified technologies to achieve meaningful market penetration~\cite{bas2022policy}. The present results introduce fleet composition as a potentially relevant additional consideration, since the same turnover that delivers emissions and energy benefits also attenuates the traffic-level consequences of a successful attack on an ACC vehicle. Future assessments of fleet-transition policy may therefore benefit from considering traffic-level disturbance propagation and cyber resilience alongside conventional environmental and consumer-welfare outcomes. %

At the operational level, the results indicate that the downstream consequences of a successful attack depend strongly on the composition and propagation characteristics of the surrounding platoon. The penetration results give this a specific interpretation, since what governs the outcome is the EV share of the platoon immediately downstream of the attacked vehicle rather than the EV share of the fleet as a whole. These results raise the question of whether lane-management strategies that increase local EV density could limit attack-induced disturbances, which the present study does not evaluate. Managed lanes have been advanced as a means of concentrating Cooperative Adaptive Cruise Control (CACC)-equipped vehicles to improve traffic stability and throughput~\cite{zhong2019effectiveness}. A related cybersecurity question is whether grouping vehicles with weaker disturbance-amplification characteristics could help localize attack-induced perturbations, whereas traffic streams with stronger amplification characteristics could face greater downstream exposure. The present study does not directly evaluate lane management, heterogeneous platoons, lane changing, or network-level operations. Our results nonetheless identify fleet composition as a factor that agencies may consider in future evaluations of managed-lane operations under cyberattack conditions. 

Finally, the results have implications for the scope of automotive cybersecurity assessment. Standards such as ISO/SAE 21434 provide a vehicle-oriented framework for cybersecurity engineering and risk management~\cite{isosae2021cybersecurity}. The present analysis suggests that vehicle-level assessment alone may not fully characterize the transportation performances of a successful attack, since similar disturbances at the attacked vehicle can produce substantially different downstream outcomes depending on the surrounding platoon. Traffic-flow analysis could therefore complement existing cybersecurity engineering practices by evaluating whether attack-induced disturbances remain localized, attenuate downstream, or amplify across multiple vehicles. Such an extension would not replace vehicle-level threat analysis, vulnerability assessment, or intrusion prevention. Instead, it would add a system-level performance dimension that is particularly relevant to connected and automated traffic. 

Two considerations apply to the penetration rate gradients reported. First, the response is not uniform across leader trajectories. The attack-induced increase in TTC exposure is smaller in an all-EV platoon than in an all-ICEV platoon for 11 of the 12 trajectories and unchanged for the remaining one, and the size of the reduction varies widely between trajectories. Penetration targets therefore describe central tendency rather than a guaranteed outcome on any individual facility. Second, the sweep varies the EV share of a single 20-vehicle following platoon, which is a local quantity rather than a fleet-wide market share. Translating these gradients into fleet-level policy targets would require accounting for how vehicles of each propulsion type distribute themselves across lanes and platoons in real traffic.

\section{Conclusions}
\label{sec:conclusions}

This study investigated how stealthy false acceleration cyberattacks (e.g., stochastic false-acceleration cyberattacks) propagate through commercial ACC platoons consisting of EV- and ICEV-based vehicles. Using 12 empirical leader trajectories from the OpenACC database, four homogeneous platoon configurations are constructed by varying the ACC parameterization of both the attacked vehicle and its followers. Traffic-level performances are evaluated using TTC exposure and ASV. The observed propagation patterns are further interpreted in relation to the local string-stability characteristics of the calibrated ACC models.

The results reveal a clear asymmetry in attack-induced disturbance propagation. Across TTC exposure, aggregate ASV, and position-dependent ASV, platoons sharing the same follower ACC parameterization exhibited similar traffic responses even when the attacked vehicle differed. In contrast, changing the follower-platoon parameterization substantially altered both downstream disturbance growth and safety outcomes. Platoons with EV-based ACC followers exhibited weaker disturbance amplification and nearly constant median ASV across downstream positions, whereas platoons with ICEV-based ACC followers exhibited progressively increasing ASV and substantially greater exposure to safety-critical TTC conditions. The propulsion type of the attacked vehicle mattered mainly for how much additional disturbance the attack introduced, which was largest when the attacked vehicle was an ICEV.

These findings indicate that, for the stochastic false-acceleration attacks considered in this study, traffic-level consequences are governed less by the characteristics of the initially attacked vehicle than by the propagation characteristics of the surrounding traffic stream. The local string-stability analysis provides a mechanistic interpretation of this asymmetry: the calibrated EV-based ACC model exhibits weaker disturbance amplification over the examined operating conditions, while the ICEV-based model produces stronger downstream growth. Although the analytical framework characterizes local equilibrium behavior rather than the complete nonlinear stochastic attack process, its stability characteristics are consistent with the propagation patterns observed in the simulations. The study therefore connects individual ACC dynamics with the system-level evolution of successfully injected cyber disturbances.

The results also have implications for transportation cybersecurity policy and assessment. They suggest that cybersecurity evaluations should consider not only whether an individual automated vehicle can resist or recover from an attack, but also whether a successfully injected disturbance remains localized or propagates through interacting traffic. Fleet composition and the disturbance-propagation characteristics of deployed ACC systems may therefore be relevant to future evaluations of fleet-transition policies, traffic operations, and automotive cybersecurity practices. 

Several limitations should be acknowledged. The present analysis focused on a single class of stochastic false-acceleration attacks. The main scenarios used one primary attack intensity and fully homogeneous following platoons, and the penetration sweep varied composition only within a single platoon. Real-world traffic will involve human-driven vehicles, lane-changing behavior, network-level interactions, and a broader range of cyberattack strategies. In addition, the commercial ACC models employed in this study represent calibrated parameterizations rather than the full diversity of production systems. Future work should therefore extend the proposed framework to heterogeneous traffic environments, additional cyberattack classes (e.g., data-poisoning and denial-of-service attacks), and experimental validation using closed-track or field testing. Future work could also examine how fleet composition affects infrastructure-level risk assessment and infrastructure-assisted detection. Such efforts will further improve our understanding of how cyberattacks propagate through mixed-autonomy traffic and support the development of transportation systems that are resilient at both the vehicle and network levels.

\section*{CRediT authorship contribution statement}

The authors confirm contribution to the paper as follows: study conception and design: G. Geffen, M. Shang, and G. Leroy; data collection: G. Geffen and M. Shang; analysis and interpretation of results: G. Geffen, M. Shang, A. Sachdeva, G. Leroy, and Y.-J. Wu; draft manuscript preparation: G. Geffen, M. Shang, A. Sachdeva, G. Leroy, and Y.-J. Wu. All authors reviewed the results and approved the final version of the manuscript.

\section*{Acknowledgment}

This material is based upon work supported by the National Science Foundation Graduate Research Fellowship Program under Grant No. DGE-2137419. Any opinions, findings, and conclusions or recommendations expressed in this material are those of the author(s) and do not necessarily reflect the views of the National Science Foundation.

\bibliography{refs}
\makeatletter
\def\pct{\expandafter\@gobble\string\%}

\end{document}